\documentclass[preprint,11pt]{elsarticle}

\usepackage[a4paper,margin=20mm]{geometry}

\usepackage{amsmath,amssymb,amsthm,mathtools}
\usepackage{graphicx}
\usepackage{enumitem}
\usepackage{xcolor}
\usepackage[hidelinks]{hyperref}
\usepackage{booktabs,array,longtable}
\usepackage{algorithm}
\usepackage[noend]{algpseudocode}

\newtheorem{theorem}{Theorem}[section]
\newtheorem{lemma}[theorem]{Lemma}
\newtheorem{proposition}[theorem]{Proposition}

\newtheorem{definition}[theorem]{Definition}
\newtheorem{observation}[theorem]{Observation}

\newcommand{\R}{\mathbb{R}}

\newcommand{\RCH}{\operatorname{RCH}}

\newcommand{\ext}{\operatorname{ext}}
\newcommand{\area}{\operatorname{area}}
\newcommand{\vol}{\operatorname{vol}}

\newcommand{\ex}{\mathbb{E}}
\newcommand{\pr}{\mathbb{P}}

\newcommand{\calL}{\mathcal{L}}
\newcommand{\calS}{\mathcal{S}}

\newcommand{\ExpectedAreaRCH}{\textnormal{\textsf{ExpectedAreaRCH}}}
\newcommand{\MostLikelyRCH}{\textnormal{\textsf{MostLikelyRCH}}}
\newcommand{\TwoWeightRCH}{\textnormal{\textsf{TwoWeightRCH}}}

\newcommand{\win}{w^{\circ}}                
\newcommand{\wbd}{w^{\partial}}             
\newcommand{\score}{\operatorname{score}}   
\newcommand{\MaxRCH}{\textnormal{\textsf{MaxRCH}}}
\newcommand{\PA}{\mathsf{A}}                
\newcommand{\PB}{\mathsf{B}}
\newcommand{\PC}{\mathsf{C}}

\setlist{nosep}
\allowdisplaybreaks

\journal{Theoretical Computer Science}

\begin{document}

\begin{frontmatter}

\title{Rectilinear Convex Hull of Uncertain Points}

\author[umag]{Jos\'e Fern\'andez Goycoolea}
\ead{jose.fernandezg@umag.cl}
\ead[url]{https://orcid.org/0000-0001-5349-4348}

\author[utem]{Luis H. Herrera\corref{cor1}}
\ead{luis.herrerab@utem.cl}
\ead[url]{https://orcid.org/0000-0001-7338-7611}
\cortext[cor1]{Corresponding author.}

\author[usach]{Pablo P\'erez-Lantero}
\ead{pablo.perez.l@usach.cl}
\ead[url]{https://orcid.org/0000-0002-8703-8970}

\author[upc]{Carlos Seara}
\ead{carlos.seara@upc.edu}
\ead[url]{https://orcid.org/0000-0002-0095-1725}

\affiliation[umag]{organization={Departamento de Matemática y Física, Universidad de Magallanes},
  addressline={Avenida Bulnes 01855},
  city={Punta Arenas},
  country={Chile}}

\affiliation[utem]{organization={Departamento de Informática y Computación, Universidad Tecnológica Metropolitana},
  addressline={José Pedro Alessandri 1242, Ñuñoa},
  postcode={7800002},
  city={Santiago},
  country={Chile}}

\affiliation[usach]{organization={Departamento de Matemática y Ciencia de la Computación, Universidad de Santiago de Chile (USACH)},
  addressline={Las Sophoras 173},
  city={Santiago},
  country={Chile}}

\affiliation[upc]{organization={Departament de Matemàtiques, Universitat Politècnica de Catalunya},
  addressline={Jordi Girona 1},
  postcode={08034},
  city={Barcelona},
  country={Spain}}

\begin{abstract}
We study the rectilinear convex hull of uncertain points in the independent-existence model: we are given a set of $n$ points in $\R^d$, each of which is present independently with a known probability, and we ask questions about the rectilinear convex hull of the present points. In the plane, we compute the expected area of this random hull in $O(n\log n)$ time and $O(n)$ space, which is optimal in the algebraic decision tree model. In every fixed dimension $d\ge3$, we compute its expected volume in $O(n^{d/2})$ time and $O(n)$ space, with a weighted variant of Chan's algorithm for Klee's measure problem. We also compute a most-likely rectilinear convex hull in the plane in $O(n^2\log n)$ time and $O(n^2)$ space. Our algorithm is a sweep that selects the vertices of the hull from left to right, in three phases, and collects the probabilities of the points inside the hull by adding and returning the weights of horizontal strips as the two chains change. Without probabilities, the same sweep finds a maximum rectilinear convex subset in $O(n^2\log n)$ time and $O(n^2)$ space, which improves the previous $O(n^3)$ time bound. Finally, we show that computing a most-likely rectilinear convex hull is NP-hard, and hard to approximate, in every fixed dimension $d\ge3$.
\end{abstract}

\begin{keyword}
rectilinear convex hull \sep uncertain points \sep expected area \sep most-likely hull \sep maximum rectilinear convex subset \sep dynamic programming \sep skyline \sep NP-hardness
\end{keyword}

\end{frontmatter}

\section{Introduction}\label{intro}
\begin{figure}[ht]
        \centering
        \includegraphics[scale=1, page=1]{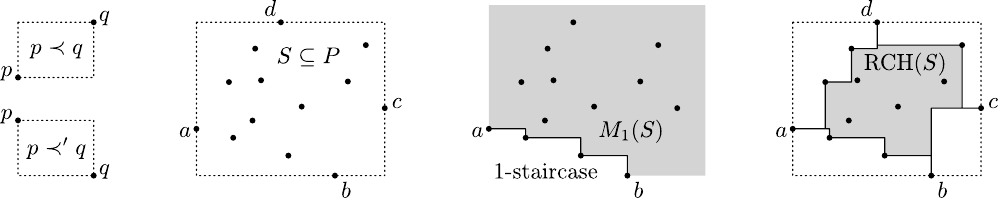}
        \caption{The notation. From left to right: the relations $p\prec q$ and $p\prec' q$; a set $S\subseteq P$ with its leftmost, bottommost, rightmost, and topmost points $a$, $b$, $c$, and $d$; the set $M_1(S)$ and the $1$-staircase of $S$; and $\RCH(S)$.}
        \label{fig:nota}
    \end{figure}

    A \emph{quadrant} of the plane is the intersection of two open half-planes whose supporting lines are parallel to the $x$- and $y$-axes, respectively. Given a finite point set $S$, we say that a quadrant is \emph{$S$-free} if it contains no point of $S$. The \emph{rectilinear convex hull} of $S$, introduced by Ottmann et al.~\cite{Ottmann1984}, is the set
    \[
        \RCH(S)=\R^2\setminus\bigcup_{Q\text{ is $S$-free}}Q .
    \]
    This is the axis-parallel counterpart of the convex hull, in which half-planes are replaced by quadrants, and it is one of the basic objects of the theory of restricted-orientation convexity~\cite{Fink2004RestrictedOrientation,Rawlins1991}. Its boundary is contained in four monotone staircases (see Figure~\ref{fig:nota}). There is, however, an important difference with the convex hull: the rectilinear convex hull may be disconnected, and some of its components may be single points ({\em pinched points}). Disconnected hulls are the main difficulty in both problems that we study.

    Uncertainty in geometric data takes two main forms: the location of a point may be imprecise, or a reported point may not exist at all. We consider the second form. In the \emph{independent-existence model} of uncertainty, the input is a fixed set of points, whose positions are known exactly, and each point is present independently with a given probability. The present points form a random set, and every geometric structure built on them becomes a random object. For the convex hull, this point of view has been studied in depth: there are results on membership and representation questions~\cite{Agarwal2017}, on the expected area and perimeter~\cite{PerezLantero2016}, on the expected diameter, width, and combinatorial complexity~\cite{Xue2019}, and on the most-likely convex hull~\cite{Suri2013}. Closer to our setting, Agrawal et al.~\cite{Agrawal2020} studied the most-likely skyline; in the plane, the points of a skyline are the vertices of one of the four staircases of the rectilinear convex hull. They computed it in $O(n\log n)$ time in the plane, and they proved that the problem is NP-hard and hard to approximate in every dimension $d\ge 3$. Other stochastic problems with an axis-parallel flavor are the maximum-box problem~\cite{Caraballo2021} and the expected volume of the union of probabilistic boxes~\cite{Yildiz2011}. Har-Peled~\cite{HarPeled2011} studied random quadrant and direction-convex hulls in a different model, in which the points are sampled from a continuous distribution.

    For point sets without uncertainty, optimization problems on convex hulls have a long history. Chv\'atal and Klincsek~\cite{Chvatal1980} found a largest convex subset of $n$ points, that is, a subset whose convex hull has the maximum number of vertices, in $O(n^3)$ time. Avis and Rappaport~\cite{Avis1985} found a largest empty convex subset, and Bautista-Santiago et al.~\cite{BautistaSantiago2011} found optimal islands, also in $O(n^3)$ time. Gonz\'alez-Aguilar et al.~\cite{Gonzalez2021} gave $O(n^3)$-time and $O(n^2)$-space algorithms that compute rectilinear convex hulls with the maximum number of points on the boundary, also under the condition that the interior contains no point of $P$, empty ones of maximum area, and ones of maximum total weight, where every point has one weight, positive or negative. Their dynamic programs use triple staircases in order to handle partial hulls that are disconnected or pinched. Thus, for both the convex hull and the rectilinear convex hull, the known algorithms for these problems take cubic time. In three dimensions, P\'erez-Lantero, Seara, and Urrutia~\cite{PerezLantero2024} studied the combinatorial structure of rectilinear convex hulls and how to construct them.

    We study the rectilinear convex hull in the independent-existence model. Let $P$ be a set of $n$ points in the plane, where each point $p\in P$ is present independently with probability $\pi(p)\in(0,1]$.\label{nt:P} We study the following two problems.
    \begin{description}[font=\normalfont,leftmargin=0pt,itemsep=2pt,topsep=4pt]
        \item[\ExpectedAreaRCH:] Given $P$ and $\pi$, compute the expected area of the rectilinear convex hull of the present points.
        \item[\MostLikelyRCH:] Given $P$ and $\pi$, compute a most-likely rectilinear convex hull, that is, a region $R$ that maximizes the probability that the rectilinear convex hull of the present points is $R$.
    \end{description}
    We also consider both problems in $\R^d$, where the area becomes the volume. Throughout the paper, we assume that the points are in \emph{general position}, that is, no two of them share a coordinate.

    For \ExpectedAreaRCH, we give an algorithm that runs in $O(n\log n)$ time and $O(n)$ space; it is optimal in the algebraic decision tree model, even when every point is present with probability one. For the convex hull, the expected area is computed from pairs of consecutive hull vertices, through a decomposition of the hull into an upper and a lower part, and this leads to quadratic algorithms~\cite{LiEtAl2015,PerezLantero2016}. This decomposition does not apply directly to the rectilinear convex hull: the hull may be disconnected, and then the staircases that bound it from below may cross those that bound it from above. Instead, we use the fact that a point of the plane that shares no coordinate with a point of $P$ belongs to the random hull exactly when each of its four open quadrants contains a present point; since the quadrants contain disjoint sets of points, these four events are independent. We integrate the resulting product over the grid induced by the points with a sweep and a segment tree, without visiting the quadratically many cells one by one. A reduction from the hypervolume indicator~\cite{Beume2009} gives the matching lower bound. In every fixed dimension $d\ge3$, the same identity, now with $2^d$ orthants, writes the expected volume as a constant number of integrals that generalize Klee's measure problem, and we compute them in $O(n^{d/2})$ time by changing one step of the divide-and-conquer algorithm of Chan~\cite{Chan2013}.

    For \MostLikelyRCH, we give an algorithm that runs in $O(n^2\log n)$ time and $O(n^2)$ space in the plane. For comparison, a most-likely convex hull of $n$ uncertain points in the plane can be computed in $O(n^3)$ time~\cite{Suri2013}. Our starting point is that the probability of a candidate hull factorizes: all its vertices must be present, all the points outside it must be absent, and the points in its interior do not matter. After taking logarithms, every point receives two weights, one for lying in the interior of the hull and one for being a vertex, and we look for a hull of maximum total weight; with these weights, every point prefers to lie in the interior. We find such a hull with a sweep that selects the vertices from left to right, in three phases separated by the topmost and the bottommost vertex. The difficulty is that, between two vertices, the points that lie inside the hull may depend on vertices that the sweep has not reached yet. The sweep therefore charges the weight of a horizontal strip provisionally to the right of a new vertex, and returns the part that is removed when the next vertex of the chain is selected. In the resulting dynamic program, a lower vertex may be inserted to the left of an upper vertex that is already selected, so there are derivations that select points out of order. We show that, because every point prefers the interior, no derivation scores more than the hull of the points that it selects. Without probabilities, the same sweep finds a maximum rectilinear convex subset, that is, a hull with the largest number of points on its boundary, in $O(n^2\log n)$ time, which improves the $O(n^3)$ time bound of Gonz\'alez-Aguilar et al.~\cite{Gonzalez2021}. To our knowledge, these are the first subcubic algorithms for both problems. Moreover, both problems are solved with the same three-phase sweep, because in both of them the objective is a sum of weights that depend on whether a point lies on the boundary or in the interior of the hull.

    In higher dimensions, the analogy with the convex hull continues, but now on the negative side. A rectilinear convex hull in $\R^d$ depends on all $2^d$ orthant directions, whereas a skyline depends on only one of them. However, a few points of probability one, which we call \emph{frame points}, fix the hull in every direction except the negative one, and what remains is a most-likely skyline problem. Together with the results of Agrawal et al.~\cite{Agrawal2020}, this shows that \MostLikelyRCH{} is NP-hard and hard to approximate in every fixed dimension $d\ge 3$.

    The paper is organized as follows. Subsection~\ref{subsec:notation} fixes the notation and the model of uncertainty. Section~\ref{sec:2} computes the expected area in the plane and the expected volume in higher dimensions, and it discusses lower bounds. Section~\ref{sec:mlrch} presents the three-phase sweep, first for maximum rectilinear convex subsets and then for the most-likely hull. Section~\ref{sec:4} proves the hardness results in dimension $d\ge3$, and Section~\ref{sec:conclusions} concludes with open problems. \ref{app:sweep} contains the proof that the sweep of Section~\ref{sec:mlrch} never overestimates the score of a hull, and the details of its fast evaluation.

\subsection{Notation and definitions}\label{subsec:notation}

    Our notation mostly follows~\cite{Gonzalez2021}. Recall that $P$ is in general position: no two points share an $x$-coordinate or a $y$-coordinate. For a set $X\subseteq\R^2$, we denote its closure by $\bar{X}$, its boundary by $\partial X$, and its interior by $\mathring{X}$.\label{nt:closure} Given a point $p$, we write $p_x$ and $p_y$ for its $x$- and $y$-coordinates, respectively.

    \begin{definition}\label{def:prec}
        For $p,q\in\R^2$, we write $p\prec q$ if $p_x<q_x$ and $p_y<q_y$, and $p\prec' q$ if $p_x<q_x$ and $p_y>q_y$.
    \end{definition}

    Any point $p$ of the plane defines four open axis-parallel quadrants, numbered counterclockwise starting from the upper-right one:
    {\renewcommand{\arraystretch}{.5}%
    \[
        \begin{array}{r|l}
            Q_2(p):=\{q\in \R^2 :q\prec' p\}~~ & ~~Q_1(p):=\{q\in \R^2 :p\prec q\} \\ & \\ \hline & \\
            Q_3(p):=\{q\in \R^2 :q\prec p\}~~ & ~~Q_4(p):=\{q\in \R^2 :p\prec' q\}.
        \end{array}
    \]}%
    Quadrant indices are taken modulo four, so that $Q_{i+2}(p)$ is the quadrant opposite to $Q_i(p)$.\label{nt:Q} Note that $q\in Q_i(p)$ if and only if $p\in Q_{i+2}(q)$; we use this fact several times.

    \begin{definition}\label{def:rch}
        For a subset $S\subseteq P$ and $i=1,2,3,4$, let
        \begin{equation}\label{eq:rch-planar}
            M_i(S):=\bigcup_{p\in S}\overline{Q_i(p)},
            \qquad
            \RCH(S):=\bigcap_{i=1}^4 M_i(S),
        \end{equation}
        with $\RCH(\varnothing)=\varnothing$.
    \end{definition}

    Thus $M_i(S)$ is the region covered by the closed $i$-th quadrants of the points of $S$, and $\RCH(S)$ consists of the points of the plane that lie in all four of these regions. It is straightforward to check that this definition coincides with the one given at the beginning of this section. If $S\neq\varnothing$, we denote by $a$, $b$, $c$, and $d$ the leftmost, bottommost, rightmost, and topmost points of $S$, respectively. Note that they are not necessarily different.\label{nt:abcd}

    \begin{definition}\label{def:extremal}
        Let $S\subseteq P$. A point $p\in S$ is \emph{$i$-extremal} if $Q_{i+2}(p)\cap S=\varnothing$. It is \emph{extremal} if it is $i$-extremal for some $i$, and $\ext(S)$ denotes the set of extremal points of $S$.
    \end{definition}

    For example, $p$ is $1$-extremal if no point of $S$ lies to its lower left. The point $a$ is $1$- and $4$-extremal, and $b$ is $1$- and $2$-extremal.

    \begin{definition}\label{def:staircase}
        Let $S\neq\varnothing$. If $a\neq b$, the \emph{$1$-staircase} of $S$ is the polygonal chain of $\partial M_1(S)$ that goes from $a$ to $b$; if $a=b$, it is the single point $a$. The $2$-, $3$-, and $4$-staircases are defined analogously; they join $b$ to $c$, $c$ to $d$, and $d$ to $a$, respectively.
    \end{definition}

    \begin{observation}\label{obs:staircases}
        The points of \(S\) on its \(i\)-staircase are precisely the \(i\)-extremal points of \(S\), and the boundary of $\RCH(S)$ is contained in the union of the four staircases of $S$.
    \end{observation}

    We now introduce uncertainty. Each point $p\in P$ is present independently with a given  probability $\pi(p)\in(0,1]$, and we write $\bar\pi(p):=1-\pi(p)$ for the probability that it is absent. Points of probability one are allowed; they are present in every realization of positive probability. They require some care in Sections~\ref{sec:2} and~\ref{sec:mlrch}, and they are the main tool of Section~\ref{sec:4}. We denote by $\calS$ the random set of present points. A fixed subset $S\subseteq P$ is called a \emph{realization} of $\calS$, and it occurs with probability
    \begin{equation}\label{eq:realization-probability}
        \pr[\calS=S]
        =\prod_{p\in S}\pi(p)\prod_{p\in P\setminus S}\bar\pi(p).
    \end{equation}
    We keep this distinction between the random set $\calS$ and a fixed set $S$ throughout the paper. When a construction is applied to $\calS$, the result is the random variable obtained by applying it to each realization; for example, $\RCH(\calS)$ is the random rectilinear convex hull. We analyze the algorithms of Sections~\ref{sec:2} and~\ref{sec:mlrch} in the real-RAM model~\cite{PreparataShamos1985}, in which arithmetic operations and comparisons on coordinates and probabilities take constant time. The hardness results of Section~\ref{sec:4} refer instead to inputs encoded in binary.

\section{Expected area and volume}\label{sec:2}

    In this section, we solve \ExpectedAreaRCH{} in $O(n\log n)$ time, and its $d$-dimensional version in $O(n^{d/2})$ time for every fixed $d\ge3$. By linearity of expectation, the expected area is the integral over the plane of the probability that a point belongs to the random hull. This probability is a product of four factors, one for each quadrant of the point (Lemma~\ref{lem:pointwise}); the factors are constant on the cells of the grid induced by the points (Subsection~\ref{subsec:cells}); and the resulting sum over the cells can be evaluated with a sweep and a segment tree (Subsection~\ref{subsec:sweep}). Subsection~\ref{subsec:higher} extends the method to $\R^d$, and Subsection~\ref{subsec:lower} discusses lower bounds.

     For a set $X\subseteq\R^2$, the probability that $X$ contains no present point is
    \[
        \Phi(X)
        :=\pr[\calS\cap X=\varnothing]
        =\prod_{p\in P\cap X}\bar\pi(p),
    \]
    where the empty product is one. We call $\Phi(X)$ the \emph{emptiness probability} of $X$.\label{nt:Phi} Note that $\Phi(X)=0$ as soon as $X$ contains a point of probability one.

\begin{figure}[ht]
        \centering
        \includegraphics[scale=1, page=2]{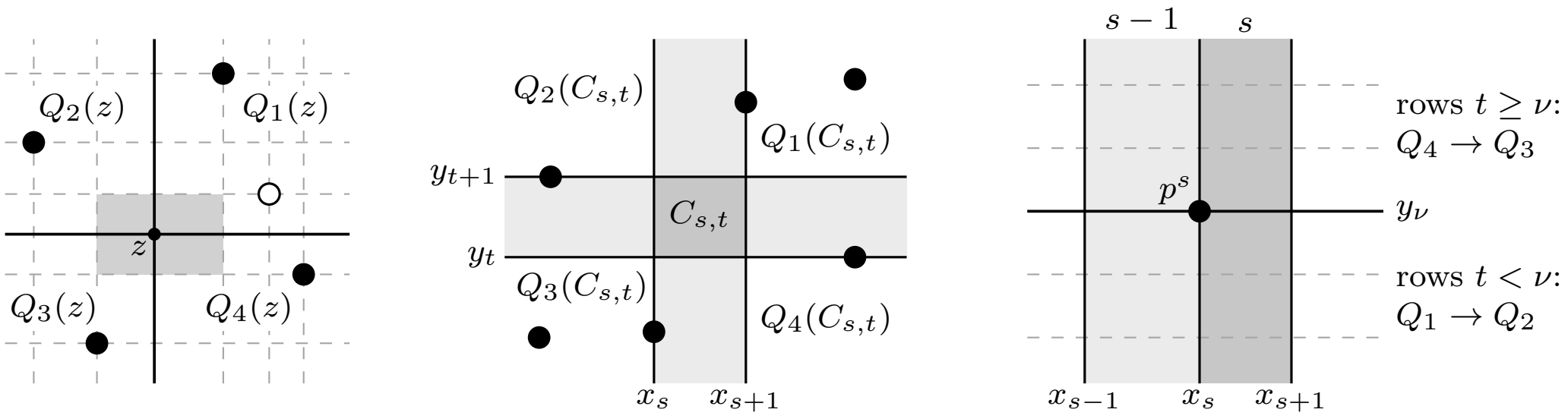}
        \caption{Left: The four open quadrants of a point $z$ in a cell of the grid induced by the points; $z\in\RCH(S)$ exactly when each of them contains a point of $S$ (black dots; the white one is absent). Middle: The two slabs of the cell $C_{s,t}$ contain no point, and the rest of the plane consists of the four closed quadrants $Q_i(C_{s,t})$; a point may lie on their boundary. Right: Passing from column $s-1$ to column $s$, the point $p^s$ moves from the right to the left of the cells. In the rows above $p^s$ it moves from the fourth quadrant to the third, and in the rows below it moves from the first to the second.}
        \label{fig:area}
    \end{figure}

    \begin{lemma}\label{lem:pointwise}
        Let $z\in\R^2$ share no coordinate with a point of $P$. Then
        \[
            \pr[z\in\RCH(\calS)]=\prod_{i=1}^{4}\bigl(1-\Phi(Q_i(z))\bigr).
        \]
    \end{lemma}
    \begin{proof}
        Let $S\subseteq P$ be a realization. By Equation~\eqref{eq:rch-planar}, $z\in M_i(S)$ if and only if $z\in\overline{Q_i(p)}$ for some $p\in S$, that is, if and only if some point of $S$ lies in $\overline{Q_{i+2}(z)}$. Since $z$ shares no coordinate with a point of $P$, no point of $P$ lies on the boundary of this quadrant, and this happens exactly when $S\cap Q_{i+2}(z)\neq\varnothing$. Hence $z\in\RCH(S)$ exactly when each of the four open quadrants of $z$ contains a point of $S$ (Figure~\ref{fig:area}, left). The four quadrants of $z$ are pairwise disjoint, so the four events ``$Q_j(z)$ contains a present point'' depend on disjoint sets of points, and they are independent. Finally, the event for $Q_j(z)$ is the complement of the event that $Q_j(z)$ contains no present point, whose probability is $\Phi(Q_j(z))$.
    \end{proof}

    In particular, a point as in Lemma~\ref{lem:pointwise} with an open quadrant that contains no point of $P$ at all lies outside the random hull with probability one.

\subsection{A sum over grid cells}\label{subsec:cells}

    We now write the integral as a finite sum. We may assume that $n\ge2$, since otherwise the area is zero. Let $x_1<\dots<x_n$ and $y_1<\dots<y_n$ be the $x$- and the $y$-coordinates of the points. For $1\le s,t\le n-1$, the \emph{cell} $C_{s,t}:=(x_s,x_{s+1})\times(y_t,y_{t+1})$ is an open rectangle; we say that it lies in \emph{column}~$s$ and in \emph{row}~$t$. Thus the cells are the open rectangles into which the vertical and horizontal lines through the points cut the \emph{bounding box} $\Gamma_0:=[x_1,x_n]\times[y_1,y_n]$ of $P$. Outside the cells, the integrand vanishes almost everywhere. Indeed, the lines through the points have measure zero, and a point that lies off these lines and outside $\Gamma_0$ has an open quadrant without points of $P$; as we just saw, it belongs to the random hull with probability zero.

    The key point is that a cell $C_{s,t}$ has four quadrants of its own. The open vertical slab $(x_s,x_{s+1})\times\R$ and the open horizontal slab $\R\times(y_t,y_{t+1})$ contain no point, and the rest of the plane is the union of four pairwise disjoint closed quadrants, one at each corner of the cell (Figure~\ref{fig:area}, middle). We denote them by $Q_1(C_{s,t}):=[x_{s+1},\infty)\times[y_{t+1},\infty)$, at the upper-right corner, and by $Q_2(C_{s,t})$, $Q_3(C_{s,t})$, and $Q_4(C_{s,t})$, at the upper-left, lower-left, and lower-right corners. Every point lies in exactly one of them, and for every point $z\in C_{s,t}$ the open quadrant $Q_i(z)$ contains exactly the points of $Q_i(C_{s,t})$. Hence we can write $\Phi_i(s,t):=\Phi(Q_i(C_{s,t}))$. Thus the probability given by Lemma~\ref{lem:pointwise} is constant on each cell. Since the expectation is a finite sum over the realizations, it can be exchanged with the integral, and Lemma~\ref{lem:pointwise} gives
    \begin{equation}\label{eq:area-cells}
        \ex[\area(\RCH(\calS))]
        =\int_{\R^2}\pr[z\in\RCH(\calS)]\,dz
        =\sum_{s=1}^{n-1}\sum_{t=1}^{n-1}(x_{s+1}-x_s)(y_{t+1}-y_t)\prod_{i=1}^{4}\bigl(1-\Phi_i(s,t)\bigr).
    \end{equation}
    For a fixed column, the four factors of all its cells can be computed in $O(n)$ time with a scan over the rows. For example, $\Phi_1(s,t)$ is the product of $\bar\pi(p)$ over the points to the right of column~$s$ and above row~$t$, and these products can be accumulated from the top row to the bottom one. Hence, after sorting, Equation~\eqref{eq:area-cells} can be evaluated in $O(n^2)$ time. The rest of this section shows how to avoid enumerating the cells.

\subsection{An \texorpdfstring{$O(n\log n)$}{O(n log n)} sweep}\label{subsec:sweep}

    The product in Equation~\eqref{eq:area-cells} is not convenient for a sweep, because each of its four factors is one minus a product. We therefore expand it:
    \[
        \prod_{i=1}^{4}\bigl(1-\Phi_i(s,t)\bigr)
        =\sum_{T\subseteq\{1,2,3,4\}}(-1)^{|T|}\,\Phi_T(s,t),
        \qquad\text{where}\quad
        \Phi_T(s,t):=\prod_{i\in T}\Phi_i(s,t),
    \]
    so that $\Phi_{\{i\}}=\Phi_i$ and $\Phi_\varnothing=1$. Hence it suffices to compute, for each of the $16$ subsets $T$ of $\{1,2,3,4\}$, the sum
    \[
        A_T:=\sum_{s=1}^{n-1}(x_{s+1}-x_s)\sum_{t=1}^{n-1}(y_{t+1}-y_t)\,\Phi_T(s,t),
    \]
    since then
    \begin{equation}\label{eq:area-AT}
        \ex[\area(\RCH(\calS))]=\sum_{T\subseteq\{1,2,3,4\}}(-1)^{|T|}A_T .
    \end{equation}
    This expansion has a probabilistic meaning. By the independence used in the proof of Lemma~\ref{lem:pointwise}, $\Phi_T(s,t)$ is the probability that the quadrants $Q_i(C_{s,t})$, $i\in T$, contain no present point. Thus $A_T$ is the expected area of the set of points of $\Gamma_0$ whose quadrants indexed by $T$ are all empty, and Equation~\eqref{eq:area-AT} is inclusion--exclusion over the four ways in which a point may fail to be in the hull. For example, $A_\varnothing=(x_n-x_1)(y_n-y_1)$ is the area of $\Gamma_0$.

    Fix $T$. The following observation is what makes a sweep possible: a point contributes to $\Phi_T(s,t)$ a factor that depends only on the quadrant of the cell in which it lies, namely $\bar\pi(p)$ if the index of this quadrant belongs to $T$, and $1$ otherwise. To find this quadrant, number the points $p^1,\dots,p^n$ from left to right, so that $p^k_x=x_k$, and let $\nu(p)$ be the rank of $p$ from bottom to top, that is, its position in the sorted list $y_1<\dots<y_n$, so that $p_y=y_{\nu(p)}$. Then the point $p^k$ lies to the left of $C_{s,t}$ if $k\le s$ and to its right otherwise, and below of $C_{s,t}$ if $\nu(p^k)\le t$ and above it otherwise. Hence
    \[
        p^k\in
        \begin{cases}
            Q_1(C_{s,t}) & \text{if } k>s \text{ and } \nu(p^k)>t,\\
            Q_2(C_{s,t}) & \text{if } k\le s \text{ and } \nu(p^k)>t,\\
            Q_3(C_{s,t}) & \text{if } k\le s \text{ and } \nu(p^k)\le t,\\
            Q_4(C_{s,t}) & \text{if } k>s \text{ and } \nu(p^k)\le t,
        \end{cases}
    \]
    and $\Phi_T(s,t)$ is the product of $\bar\pi(p^k)$ over the points $p^k$ whose quadrant index belongs to $T$. For instance, if $T=\{1\}$, then $\Phi_T(s,t)$ is the product of $\bar\pi(p)$ over the points to the right of column~$s$ and above row~$t$. We also apply this rule with $s=0$, which describes a column to the left of all the points, and we define $\Phi_T(0,t)$, and below $\tilde\Phi_T(0,t)$, in the same way; the sweep starts there.

\begin{figure}[ht]
        \centering
        \includegraphics[scale=1, page=3]{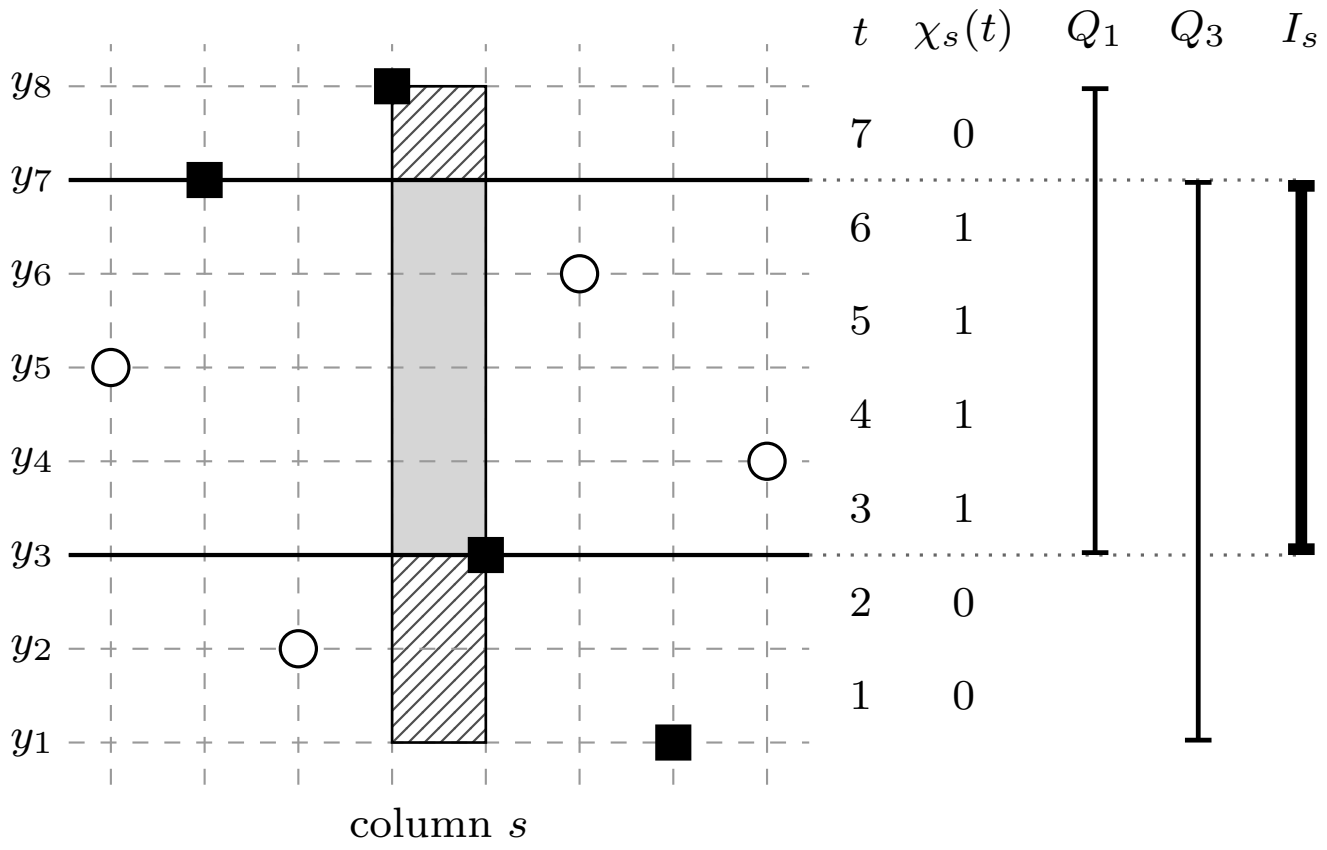}
        \caption{The interval $I_s$ for $T=\{1,3\}$. Squares are the points of $P_1$, and circles are those of $P_2$. A point of $P_1$ to the right of the column lies in the first quadrant of the cells below it, and one to the left lies in the third quadrant of the cells above it. Hence $\chi_s(t)=0$ in the hatched cells, and $I_s$ consists of the rows between the two thick lines: above the highest point of $P_1$ to the right of the column, which is the one of largest rank, and below the lowest such point to the left, which is the one of smallest rank. On the right, we show the index $t$ of each row, the value $\chi_s(t)$, and, as bars, the rows in which $Q_1$ and $Q_3$ are disjoint from $P_1$, together with their intersection $I_s$.}
        \label{fig:intervals}
    \end{figure}

    Points of probability one need some care, because their factors may be zero, and a zero factor cannot be divided out during a sweep. We therefore separate them from the other points. Thus, let $P_1:=\{p\in P:\pi(p)=1\}$ and $P_2:=P\setminus P_1$, and for a set $X\subseteq\R^2$ let
    \[
        \tilde\Phi(X):=\prod_{p\in P_2\cap X}\bar\pi(p).
    \]
    Then $\Phi(X)=\tilde\Phi(X)$ if $X\cap P_1=\varnothing$, and $\Phi(X)=0$ otherwise. Hence $\Phi_T(s,t)$ splits as
    \[
        \Phi_T(s,t)=\chi_s(t)\,\tilde\Phi_T(s,t),\qquad\text{where}\quad \tilde\Phi_T(s,t):=\prod_{i\in T}\tilde\Phi(Q_i(C_{s,t})),
    \]
    and $\chi_s(t)$ is the indicator function that equals $1$ if $Q_i(C_{s,t})\cap P_1=\varnothing$ for every $i\in T$, and $0$ otherwise. In other words, $\tilde\Phi_T(s,t)$ is the product of $\bar\pi(p^k)$ over the points $p^k\in P_2$ whose quadrant index belongs to $T$, and all its factors are positive. The sweep below maintains only $\tilde\Phi_T(s,t)$, and the indicator is applied at the end, when the values of a column are added up. This is cheap because, for a fixed column $s$, the rows $t$ with $\chi_s(t)=1$ form an interval $I_s$ (Figure~\ref{fig:intervals}). Indeed, by the rule above, $Q_i(C_{s,t})$ is disjoint from $P_1$ if and only if, for every $p^k\in P_1$,
    \begin{align*}
        i=1:&\quad t\ge\nu(p^k)\ \text{whenever}\ k>s, & i=2:&\quad t\ge\nu(p^k)\ \text{whenever}\ k\le s,\\
        i=4:&\quad t<\nu(p^k)\ \text{whenever}\ k>s, & i=3:&\quad t<\nu(p^k)\ \text{whenever}\ k\le s.
    \end{align*}
    Each condition defines an interval of rows, possibly empty, and $I_s$ is the intersection of the intervals with $i\in T$ (all the rows if $T=\varnothing$). The endpoints of $I_1,\dots,I_{n-1}$ follow from prefix and suffix maxima and minima of the ranks of the points of $P_1$, so they can all be computed in $O(n)$ time after sorting.

    We now sweep the columns from left to right. We store the values $(y_{t+1}-y_t)\,\tilde\Phi_T(s,t)$ of the current column in the leaves of a segment tree over the rows~\cite{PreparataShamos1985}. With this tree, multiplying all the values of a prefix or a suffix of the rows by a positive constant takes $O(\log n)$ time, and so does computing the sum of the values of an interval of rows; Y{\i}ld{\i}z et al.~\cite{Yildiz2011} use a related tree to maintain the expected length covered by probabilistic intervals. The tree for the column $s=0$ is built in $O(n)$ time from prefix and suffix products: every point $p\in P_2$ lies in the first quadrant of the cells of the rows $t<\nu(p)$ and in the fourth quadrant of those of the rows $t\ge\nu(p)$, so it contributes the factor $\bar\pi(p)$ to the former if $1\in T$ and to the latter if $4\in T$.

    When we pass from column $s-1$ to column $s$, a single point changes its position with respect to the cells, namely $p^s$, which moves from the right to the left of the cells (Figure~\ref{fig:area}, right). Let $\nu=\nu(p^s)$. In the rows $t<\nu$, which lie below $p^s$, the point moves from the first quadrant to the second, and in the rows $t\ge\nu$, which lie above $p^s$, it moves from the fourth quadrant to the third. Hence, if $p^s\in P_2$, we multiply the values of the prefix of rows $t<\nu$ by $\bar\pi(p^s)$ if $2\in T$ and by $1/\bar\pi(p^s)$ if $1\in T$, and those of the suffix of rows $t\ge\nu$ by $\bar\pi(p^s)$ if $3\in T$ and by $1/\bar\pi(p^s)$ if $4\in T$; all these factors are positive. If $p^s\in P_1$, the tree does not change, and only the interval $I_s$ does. In both cases, we add to $A_T$ the value
    \[
        (x_{s+1}-x_s)\sum_{t=1}^{n-1}(y_{t+1}-y_t)\,\chi_s(t)\,\tilde\Phi_T(s,t)=(x_{s+1}-x_s)\sum_{t\in I_s}(y_{t+1}-y_t)\,\tilde\Phi_T(s,t),
    \]
    which is a range query; it is zero if $I_s$ is empty. After sorting the points by both coordinates, the sweep takes $O(n\log n)$ time and $O(n)$ space for each of the $16$ sets $T$. By Equation~\eqref{eq:area-AT}, we obtain the following result.

    \begin{theorem}\label{thm:area}
        The expected area $\ex[\area(\RCH(\calS))]$ can be computed in $O(n\log n)$ time and $O(n)$ space.
    \end{theorem}

\subsection{Higher dimensions}\label{subsec:higher}

     The pointwise identity of Lemma~\ref{lem:pointwise} holds in $\R^d$ with the same proof. What changes is the evaluation of the integral: the grid induced by the points now has up to $(n-1)^d$ cells, and the role of the segment tree will be played by an algorithm for Klee's measure problem.

    Let $d\ge2$. In $\R^d$, orthants are described by sign vectors. Let $\Sigma_d:=\{-1,+1\}^d$. We write the entries $+1$ and $-1$ of a sign vector as $+$ and $-$, respectively, and we denote the positive and the negative sign vectors by $\sigma^+:=(+,\dots,+)$ and $\sigma^-:=(-,\dots,-)$, respectively.\label{nt:sigma} A sign vector $\sigma\in\Sigma_d$ and a point $z\in\R^d$ determine the open orthant
    \[
        Q_\sigma(z):=\{x\in\R^d:\sigma_i(x_i-z_i)>0\text{ for }i=1,\dots,d\}.
    \]
   Let $P\subset\R^d$ be a set of $n$ points, let $\Phi$ be defined as in the plane, and let $\Gamma_0$ be the bounding box of $P$, that is, the smallest axis-parallel box that contains $P$. As in Equation~\eqref{eq:rch-planar}, the rectilinear convex hull $\RCH(S)$ of a set $S\subseteq P$ is the intersection, over all $\sigma\in\Sigma_d$, of the sets 
   $M_\sigma(S):=\bigcup_{p\in S}\overline{Q_\sigma(p)}$.
   The $2^d$ open orthants of a point are pairwise disjoint. Hence, if $z\in\R^d$ shares no coordinate with a point, then
    \[
        \pr[z\in\RCH(\calS)]=\prod_{\sigma\in\Sigma_d}\bigl(1-\Phi(Q_\sigma(z))\bigr),
    \]
    and this probability is zero outside $\Gamma_0$. Expanding the product as in Subsection~\ref{subsec:sweep}, we obtain
    \begin{equation}\label{eq:volume-expansion}
        \ex[\vol(\RCH(\calS))]=\sum_{T\subseteq\Sigma_d}(-1)^{|T|}A_T,
        \qquad
        A_T:=\int_{\Gamma_0}\prod_{\sigma\in T}\Phi(Q_\sigma(z))\,dz .
    \end{equation}
    The number of terms, $2^{2^d}$, depends only on $d$, although it grows fast: it is $256$ for $d=3$.

    As in the plane, the integrand of $A_T$ is a product over the points. A point $p$ lies in $Q_\sigma(z)$ exactly when $z$ lies in the opposite orthant $Q_{-\sigma}(p)$. Hence $p$ contributes the factor $\bar\pi(p)$ when $z$ lies in one of the orthants $Q_{-\sigma}(p)$ with $\sigma\in T$, and the factor $1$ otherwise. Inside $\Gamma_0$, these orthants are boxes. Therefore each $A_T$ is the integral
    \begin{equation}\label{eq:weighted-measure}
        \int_\Gamma\prod_{D\in\mathcal B:\,z\in D}\omega_D\,dz
    \end{equation}
    over the box $\Gamma=\Gamma_0$, where $\mathcal B$ is a family of at most $2^dn$ axis-parallel boxes, every box $D$ has a weight $\omega_D$, $0\leq \omega_D \leq 1$, and the empty product is $1$. Namely, for $A_T$ the family $\mathcal B$ consists of the boxes $\overline{Q_{-\sigma}(p)}\cap\Gamma_0$, for $p\in P$ and $\sigma\in T$, and the box defined by $p$ has weight $\omega_D=\bar\pi(p)$. Recall that Klee's measure problem asks for the volume of the union of $n$ axis-parallel boxes in $\R^d$, and that the algorithm of Chan~\cite{Chan2013} solves it in $O(n^{d/2})$ time for $d\ge3$. The integral Equation~\eqref{eq:weighted-measure} generalizes this problem: if all the weights are zero, it is the volume of the part of $\Gamma$ that the boxes do not cover. Equivalently, if every box $D$ is present independently with probability $1-\omega_D$, then Equation~\eqref{eq:weighted-measure} is the expected volume of the part of $\Gamma$ that the present boxes do not cover. Y{\i}ld{\i}z et al.~\cite{Yildiz2011} maintain the expected volume of the union of such probabilistic boxes in $O(n^{(d-1)/2}\log n)$ amortized time per insertion or deletion. For a static set of boxes, we show that Equation~\eqref{eq:weighted-measure} can be evaluated within the running time of Chan's algorithm.

\begin{figure}[h]
        \centering
        \includegraphics[scale=1.2, page=4]{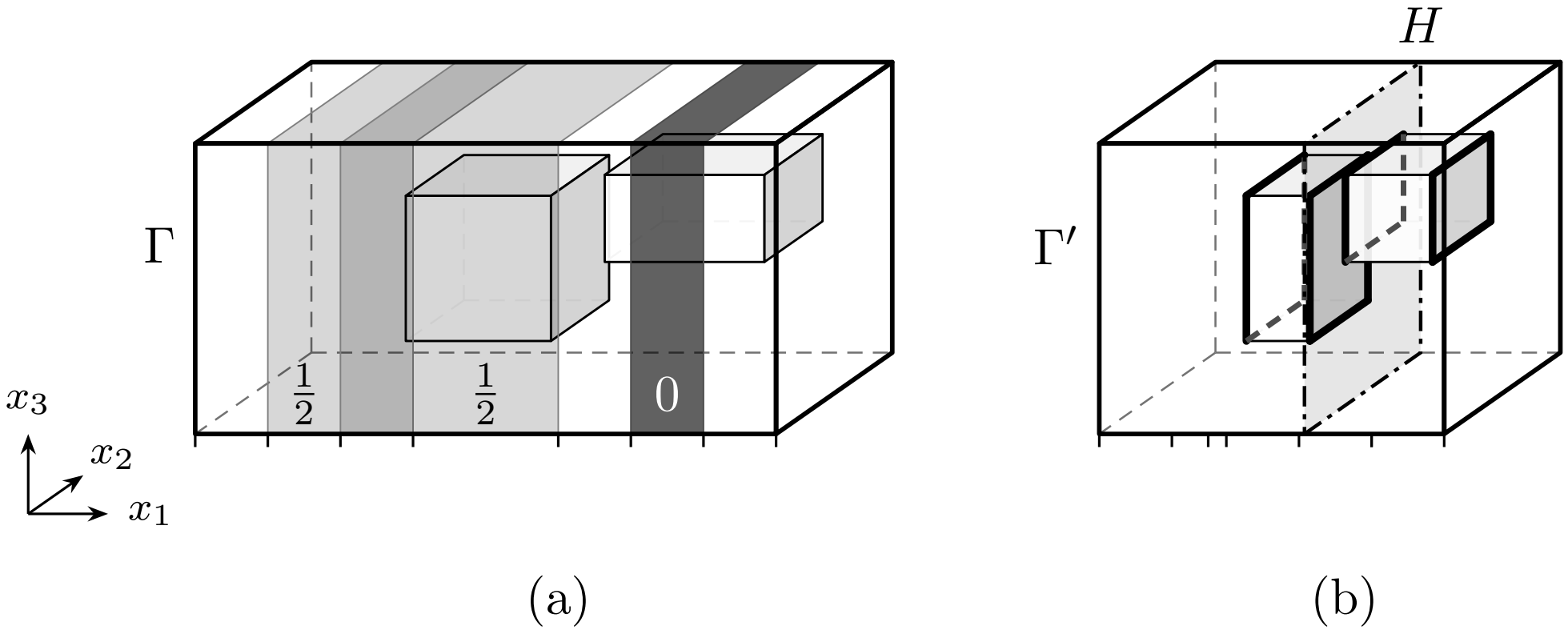}
        \caption{One level of the recursion in the proof of Theorem~\ref{thm:volume}, for $d=3$. (a)~A cell $\Gamma$ with three slabs orthogonal to the first axis, of weights $\tfrac12$, $\tfrac12$, and $0$ (shaded; where the first two overlap, the factor is $\tfrac14$), and two other boxes. (b)~The simplification removes the slabs and replaces every first coordinate $t$ by $\psi_1(t)$, so that the ticks below $\Gamma$ are mapped to the ticks below the new cell $\Gamma'$; by Lemma~\ref{lem:weighted-simplification}, the integral Equation~\eqref{eq:weighted-measure} does not change. The thick edges are the $(d-2)$-faces orthogonal to the first axis. The cutting step splits $\Gamma'$ by the plane $H$, at a weighted median of their first coordinates, and the algorithm recurses on both sides.}
        \label{fig:chan}
    \end{figure}

    Let us briefly recall this Chan's algorithm~\cite{Chan2013}; we will change only one of its steps (Figure \ref{fig:chan}). The algorithm is recursive. Each call receives a box $\Gamma$, called a \emph{cell}, together with the boxes of $\mathcal B$ that meet it, and computes the integral Equation~\eqref{eq:weighted-measure} over $\Gamma$; the first call receives $\Gamma=\Gamma_0$ and the whole family $\mathcal B$. Each call performs two steps. The first step \emph{simplifies} the input: every box whose intersection with $\Gamma$ is a slab $\{x\in\Gamma:\alpha\le x_i\le\beta\}$ is removed, and the cell is compressed along the $i$-th axis. The second step \emph{cuts} the cell by an axis-parallel hyperplane into two cells, each meeting few $(d-2)$-faces of the boxes, and recurses on both of them. Only the simplification depends on what is integrated. In Klee's problem, a slab covers its whole part of the cell, so Chan shrinks the union of the slabs to length zero. In our problem, a slab multiplies the integrand by its weight on its part of the cell, so we shrink the cell along that axis by this factor.

    More precisely, fix an axis $i$, and let $\gamma_i$ be the smallest $i$-th coordinate of $\Gamma$. Let $\mathcal B_i$ be the set of boxes whose intersection with $\Gamma$ is a slab $\{x\in\Gamma:\alpha_D\le x_i\le\beta_D\}$; a box that contains $\Gamma$ is put in one of these sets. Inside $\Gamma$, the boxes of $\mathcal B_i$ contribute the factor
    \[
        h_i(t):=\prod_{D\in\mathcal B_i:\,\alpha_D\le t\le\beta_D}\omega_D,
    \]
    which depends only on the $i$-th coordinate $t$ of $z$. We remove the boxes of $\mathcal B_i$, and we replace every $i$-th coordinate $t$ of $\Gamma$ and the remaining boxes by
    \[
        \psi_i(t):=\int_{\gamma_i}^{t}h_i(s)\,ds .
    \]
    The map $\psi_i$ is nondecreasing and piecewise linear. It has slope $h_i(t)$, and it collapses to a point every interval on which $h_i$ vanishes. If all the weights are zero, $\psi_i$ is exactly the compression used by Chan.\label{nt:psi} More generally, Chan~\cite[Section~IV.A]{Chan2013} uses the same change of coordinates to handle univariate density functions; here, the weights of the slabs play the role of these densities. Intuitively, an interval of length $\ell$ on which the slabs multiply the integrand by $h$ is replaced by an interval of length $h\ell$, which has the same weighted measure.

    \begin{lemma}\label{lem:weighted-simplification}
        The simplification does not change the integral Equation~\eqref{eq:weighted-measure} over the current cell. If the coordinates of the boxes are sorted along every axis, it takes linear time and keeps them sorted.
    \end{lemma}
    \begin{proof}
        Fix an axis $i$ and all the coordinates of $z$ except $t=z_i$. The integrand becomes $h_i(t)\,G(t)$, where $G$ is a step function with breakpoints at the $i$-th coordinates of the remaining boxes, and $h_i=\psi_i'$ almost everywhere. The substitution $s=\psi_i(t)$ turns $\int h_i(t)\,G(t)\,dt$ into the integral of the simplified integrand, whose breakpoints are the images of those of $G$. The intervals that $\psi_i$ collapses are those where $h_i=0$, so they contribute zero. One scan of the sorted endpoints of the slabs computes $h_i$ and $\psi_i$, keeping the number of zero factors and the product of the nonzero ones, so that no division by zero is needed. A second scan maps the remaining coordinates, which stay sorted because $\psi_i$ is nondecreasing.
    \end{proof}

    \begin{theorem}\label{thm:volume}
        For every fixed $d\ge3$, the expected volume $\ex[\vol(\RCH(\calS))]$ of $n$ uncertain points in $\R^d$ can be computed in $O(n^{d/2})$ time and $O(n)$ space.
    \end{theorem}
    \begin{proof}
        By Equation~\eqref{eq:volume-expansion}, it suffices to compute the $2^{2^d}$ integrals $A_T$, and each of them is the integral Equation~\eqref{eq:weighted-measure} over $\Gamma_0$, with at most $2^dn$ boxes. We run the algorithm of Chan from the cell $\Gamma_0$, with the simplification above, where the sets $\mathcal B_1,\dots,\mathcal B_d$ are computed at the beginning of the step. As in Chan~\cite[Section~II]{Chan2013}, a $(d-2)$-face orthogonal to the $i$-th and the $j$-th axes has weight $2^{(i+j)/d}$, and $W$ denotes the total weight of those $(d-2)$-faces that meet the interior of the cell. Every box has $4\binom d2$ faces of dimension $d-2$, and each of them has weight less than $4$. Hence initially $W=O(n)$, because $d$ is fixed.

        We first consider the simplification of a cell of weight $W$. A box that meets the interior of the cell and is not a slab inside it has a $(d-2)$-face, in which two of its facets meet, that crosses the interior of the cell. Hence at most $W$ boxes survive the simplification. The compression does not increase the weight, because the maps $\psi_i$ are nondecreasing and send the boundary of the cell to the boundary of the new cell. It may, however, turn a surviving box into a slab of the new cell, so the weight after the compression may be smaller than the number of surviving boxes. As in Chan's algorithm, such boxes are removed by the simplification at the next level, and boxes that collapse to measure zero are discarded. In particular, if no $(d-2)$-face meets the interior of the new cell, then every remaining box is a slab or contains the cell; one more simplification removes all of them, and the integral is the volume of the resulting cell.

        The cutting step uses only the boxes and not their weights. As in Chan~\cite[Section~II]{Chan2013}, it cuts the cell at a weighted median of the first coordinates of the $(d-2)$-faces orthogonal to the first axis (anywhere, if there is none), and it renumbers the axes cyclically: the first axis becomes the $d$-th one, and the $j$-th axis becomes the $(j-1)$-th one for $j\ge2$. By Lemma~\ref{lem:weighted-simplification}, the simplification preserves the integral and keeps the coordinates sorted, so it remains to see how the weight decreases at a cut. Let $W_1$ be the total weight of the $(d-2)$-faces orthogonal to the first axis that meet the interior of the cell, and let $W_0:=W-W_1$. By the choice of the cut, each of the two new cells meets such faces of total weight at most $W_1/2$. After the renumbering, a face orthogonal to the first and the $j$-th axes, of weight $2^{(1+j)/d}$, has weight $2^{(d+j-1)/d}=2^{(d-2)/d}\cdot2^{(1+j)/d}$, and every other face has $2^{-2/d}$ times its previous weight. Hence the weight $W'$ of each new cell satisfies
        \[
            W'\le 2^{(d-2)/d}\,\frac{W_1}{2}+2^{-2/d}\,W_0=2^{-2/d}\,W .
        \]
        Let $T(k,W)$ be the running time for at most $k$ boxes of total face weight at most $W$. The simplification gives $T(k,W)\le T(W,W)+O(k)$, and the cut gives $T(k,W)\le 2\,T(k,W/2^{2/d})+O(k)$. Combining the two, $T(W):=T(W,W)$ satisfies $T(W)\le 2\,T(W/2^{2/d})+O(W)$. Hence $T(W)=O(W^{d/2})$ for $d\ge3$. The two new cells are processed one after the other, so the space is linear (see Chan~\cite[Section~II]{Chan2013}). Since initially $W=O(n)$, and the number of integrals depends only on $d$, the theorem follows.
    \end{proof}

\subsection{Lower bounds}\label{subsec:lower}

    It is natural to ask whether the running times of Theorems~\ref{thm:area} and~\ref{thm:volume} can be improved. In the plane, the answer is negative in the algebraic decision tree model, and the reason is that computing the expected volume is at least as hard as computing the hypervolume indicator, even when every point has probability one.

    Recall that the hypervolume indicator of a set $U\subset(0,\infty)^d$ is the volume of $\bigcup_{q\in U}[0,q_1]\times\dots\times[0,q_d]$. Given a set $U$ of $n$ points, let $M$ be a number larger than every coordinate of a point of $U$. We add to $U$ the origin and, for every $\sigma\in\Sigma_d$ other than $\sigma^+$ and $\sigma^-$, the point whose $i$-th coordinate is $M+j$ if $\sigma_i=+$ and $-j$ otherwise, where these $2^d-2$ sign vectors are numbered from $1$ to $2^d-2$ in any order and $j$ is the number of $\sigma$; the distinct shifts keep the added points in general position. We give probability one to every point. Every point of  $[0,M]^d$ has a point of $P$ in each open orthant except the positive one, so it lies in the hull exactly when its positive orthant contains a point of $U$. Almost every point outside $[0,M]^d$ has an empty orthant. Hence, up to a set of measure zero, the hull is $\bigcup_{q\in U}[0,q_1]\times\dots\times[0,q_d]$, and its volume is the hypervolume indicator of $U$. This indicator requires $\Omega(n\log n)$ time in the algebraic decision tree model of bounded degree for every $d\ge2$ (see Beume et al.~\cite[Theorem~1]{Beume2009}), and the reduction takes linear time.

\section{The most-likely planar rectilinear convex hull}\label{sec:mlrch}

    \begin{theorem}\label{thm:most-likely-rch}
        A most-likely rectilinear convex hull of $n$ uncertain points in general position in the plane can be computed in $O(n^2\log n)$ time and $O(n^2)$ space.
    \end{theorem}

    In this section we prove Theorem~\ref{thm:most-likely-rch}. In Subsection~\ref{subsec:maxrch}, we solve the \MaxRCH{} problem in $O(n^2\log n)$ time and $O(n^2)$ space, by selecting the points of a solution from left to right in three phases. This improves the $O(n^3)$-time algorithm of Gonz\'alez-Aguilar et al.~\cite{Gonzalez2021}. In Subsection~\ref{subsec:mlrch-sweep}, we will use the same three phases for the \MostLikelyRCH{} problem. Which points lie inside the hull depends on vertices the sweep has not reached yet, so their weights are charged provisionally, as horizontal strips, and corrected as the two chains are built.

\subsection{A three-phase algorithm for maximum rectilinear convex subsets}\label{subsec:maxrch}

    Next proposition is a direct consequence of Definitions~\ref{def:rch} and~\ref{def:extremal} and the general position of $P$.

    \begin{proposition}\label{prop:ext}
        Let $S\subseteq P$ and $R=\RCH(S)$. Then $\RCH(\ext(S))=R$ and $P\cap\partial R=\ext(S)$.
    \end{proposition}

    We say that a set $S\subseteq P$ is in \emph{rectilinear convex position} if $S=\ext(S)$. In the \MaxRCH{} problem, we look for a subset $S\subseteq P$ such that $\partial\RCH(S)$ contains as many points of $P$ as possible. By Proposition~\ref{prop:ext}, if we replace $S$ by $\ext(S)$, then neither $\RCH(S)$ nor the set of points of $P$ on its boundary changes. Thus, the \MaxRCH{} problem asks for a subset of $P$ of maximum size in rectilinear convex position.

    \begin{theorem}\label{thm:maxrch}
        For $n$ points in general position, the \MaxRCH{} problem can be solved in $O(n^2\log n)$ time and $O(n^2)$ space.
    \end{theorem}

    Let $S\subseteq P$ be a set in rectilinear convex position with $|S|\ge2$, and let $a$, $b$, $c$, and $d$ be its leftmost, bottommost, rightmost, and topmost points (Subsection~\ref{nt:abcd}). We say that $\RCH(S)$ is \emph{vertically separable} if $d_x<b_x$; this is equivalent to~\cite[Definition~2.10]{Gonzalez2021}. This condition decides which staircases might cross. The $1$-staircase lies between the vertical lines through $a$ and $b$, and the $3$-staircase between those through $d$ and $c$, so they might cross only if $d_x<b_x$; analogously, the $2$- and the $4$-staircases might cross only if $b_x<d_x$. Hence, if $\RCH(S)$ is vertically separable, then its staircases might cross only between $d$ and $b$, where the $1$- and the $3$-staircases both descend, and the algorithm has to handle only this case. Let $P'$ and $S'$ be the reflections of $P$ and $S$ about the $x$-axis. By~\cite[Lemma~2.11]{Gonzalez2021}, $\RCH(S)$ or $\RCH(S')$ is vertically separable. In the rest of this subsection we assume that $\RCH(S)$ is vertically separable. The case $b_x<d_x$ is handled by applying the algorithm to $P'$.

    Let $p\in S$. If $p_x<b_x$, then $b\in Q_4(p)$, and hence $p$ is not $2$-extremal. Analogously, if $p_x>b_x$, then $p$ is not $1$-extremal; if $p_x<d_x$, then $p$ is not $3$-extremal; and if $p_x>d_x$, then $p$ is not $4$-extremal. Since $S=\ext(S)$, every point of $S$ to the left of $d$ is $1$- or $4$-extremal, every point between $d$ and $b$ is $1$- or $3$-extremal, and every point to the right of $b$ is $2$- or $3$-extremal.

    The points of the $1$- and $2$-staircases of $S$ form the \emph{lower chain} of $S$, and the points of the $4$- and $3$-staircases of $S$ form the \emph{upper chain} of $S$ (Observation~\ref{obs:staircases}). Both chains start at $a$ and end at $c$. A point $p\in S$ with $d_x<p_x<b_x$ might be both $1$- and $3$-extremal; such a point is a \emph{pinched point} of $\RCH(S)$~\cite[Definition~2.6]{Gonzalez2021}. We assign every pinched point to the lower chain only. With this convention, every point of $S$ other than $a$ and $c$ belongs to exactly one chain. Observe that, in increasing order of abscissa, the ordinates of the points of the lower chain decrease from $a$ to $b$ and increase from $b$ to $c$, and the ordinates of the points of the upper chain increase from $a$ to $d$ and decrease from $d$ to $c$. In particular, every point of the lower chain to the right of $b$ lies below $c$ or is $c$, and every point of the upper chain to the right of $d$ lies above $c$ or is $c$.

\begin{figure}[ht]
        \centering
        \includegraphics[scale=1, page=5]{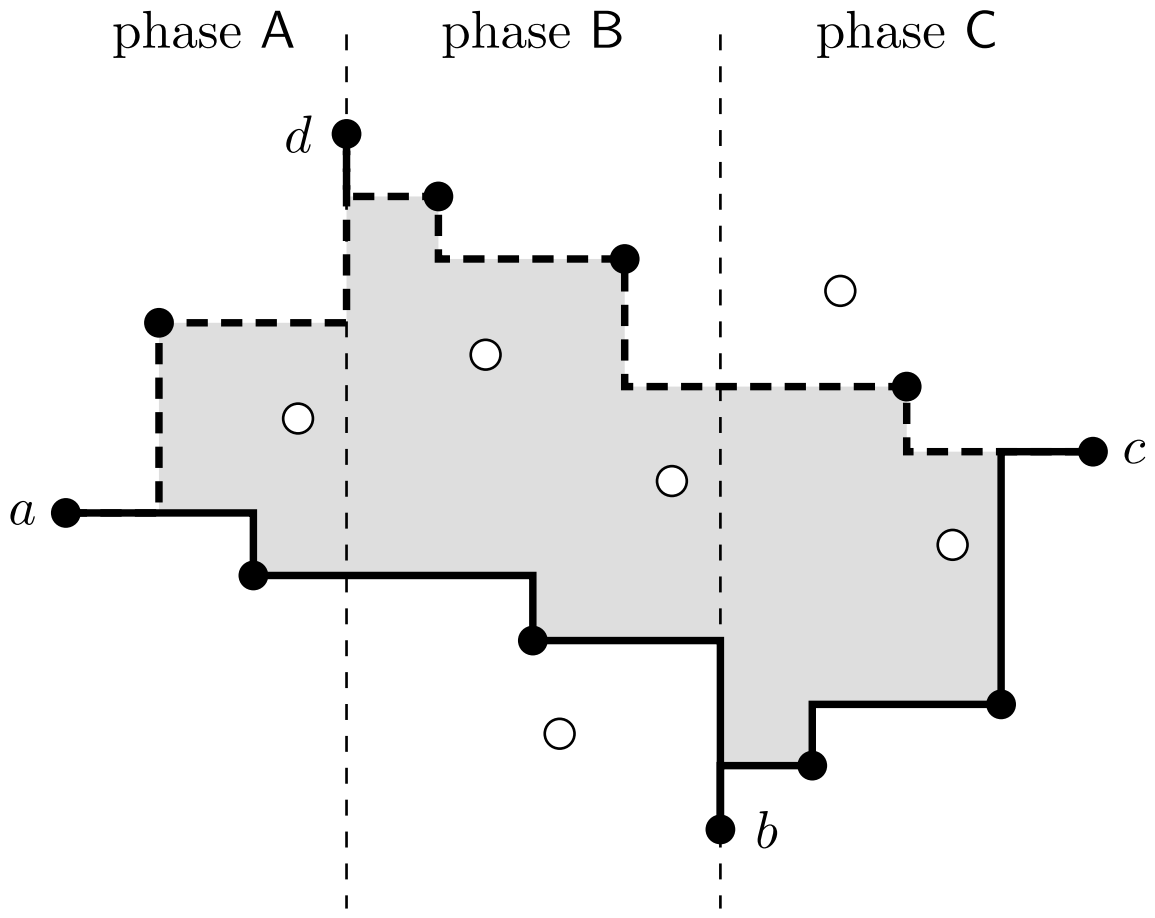}
        \caption{A set $S$ in rectilinear convex position (black), its rectilinear convex hull (gray), and six points of $P\setminus S$ (white). The lower chain is drawn solid and the upper chain dashed. The vertical lines through $d$ and $b$ separate the three phases.}
        \label{fig:phases}
    \end{figure}

    We select the points of $S$ in increasing order of abscissa. At each moment, the \emph{floor} is the last selected point of the lower chain, and the \emph{ceiling} is the last selected point of the upper chain. At the beginning, both the floor and the ceiling are $a$. We are in \emph{phase}~$\PA$ until $d$ is selected, in phase~$\PB$ from the selection of $d$ until the selection of $b$, and in phase~$\PC$ after the selection of $b$ (see Figure~\ref{fig:phases}). Each phase corresponds with a table that will be filled recursively; if $a=d$, then phase~$\PA$ is empty, and the process starts at phase~$\PB$.

    For $\mathsf X\in\{\PA,\PB,\PC\}$ and $p,q\in P$, the entry $\mathsf X(p,q)$ is the maximum number of points that can be selected in phase~$\mathsf X$ with floor $p$ and ceiling $q$. We use $r$ and $s$ to denote the floor and the ceiling before the last selection. We set $\PA(p,p)=\PB(p,p)=1$ for every $p\in P$, and all other entries to $-\infty$. The entries $\PA(p,p)$ and $\PB(p,p)$ correspond to the selection of $a=p$ and to the case $a=d=p$, respectively. The other entries are given by the following recurrences, where $1+(-\infty)=-\infty$ and the maximum over the empty set is $-\infty$:
    \begin{alignat}{3}
        &\text{Phase }\PA\quad &\PA(p,q)&=1+\max\{\PA(p,s): s_x<q_x,\ p_y\le s_y<q_y\}&\quad&\text{if }p\in Q_3(q),\label{eq:mx-A-up}\\*
        &&\PA(p,q)&=1+\max\{\PA(r,q): r_x<p_x,\ p_y<r_y\le q_y\}&&\text{if }q\in Q_2(p),\label{eq:mx-A-low}\\
        &\text{Phase }\PB\quad &\PB(p,q)&=\max\bigl\{\PA(p,q),\ 1+\max\{\PB(p,s): s_x<q_x,\ s_y>q_y\}\bigr\}&&\text{if }p\in Q_3(q),\label{eq:mx-B-up}\\*
        &&\PB(p,q)&=1+\max\{\PB(r,q): r_x<p_x,\ p_y<r_y\le q_y\}&&\text{if }q\in Q_2(p),\label{eq:mx-B-low}\\
        &\text{Phase }\PC\quad &\PC(p,q)&=1+\max\{\PC(p,s): s_x<q_x,\ s_y>q_y\}&&\text{if }p\in Q_3(q),\label{eq:mx-C-up}\\*
        &&\PC(p,q)&=\max\bigl\{\PB(p,q),\ 1+\max\{\PC(r,q): r_x<p_x,\ r_y<p_y\}\bigr\}&&\text{if }q\in Q_2(p).\label{eq:mx-C-low}
    \end{alignat}
    The terms of these recurrences correspond to the following selections.
    \begin{itemize}[leftmargin=*,itemsep=2pt,topsep=3pt]
        \item \emph{Phase~$\PA$.} In Equation~\eqref{eq:mx-A-up}, the floor $p$ and the ceiling $s$ are the bottommost and the topmost selected points, and a point $q$ with $q_y>s_y$ is selected; $q$ becomes the ceiling. In~Equation\eqref{eq:mx-A-low}, the floor $r$ and the ceiling $q$ are the bottommost and the topmost selected points, and a point $p$ with $p_y<r_y$ is selected; $p$ becomes the floor.
        \item \emph{Phase~$\PB$.} The first term of Equation~\eqref{eq:mx-B-up} changes from phase~$\PA$ to phase~$\PB$ without selecting a point; it corresponds to $q=d$. In the second term of Equation~\eqref{eq:mx-B-up}, the floor $p$ is the bottommost selected point, and a point $q$ with $p_y<q_y<s_y$ is selected; $q$ becomes the ceiling. In~\eqref{eq:mx-B-low}, the floor $r$ is the bottommost selected point, and a point $p$ with $p_y<r_y$ is selected; $p$ becomes the floor.
        \item \emph{Phase~$\PC$.} In Equation~\eqref{eq:mx-C-up}, a point $q$ with $p_y<q_y<s_y$ is selected; $q$ becomes the ceiling. The first term of Equation~\eqref{eq:mx-C-low} changes from phase~$\PB$ to phase~$\PC$ without selecting a point; it corresponds to $p=b$, which lies to the right of the ceiling. In the second term of Equation~\eqref{eq:mx-C-low}, a point $p$ with $r_y<p_y<q_y$ is selected; $p$ becomes the floor.
    \end{itemize}
    We call the terms that select a new floor \emph{lower terms}, the terms that select a new ceiling \emph{upper terms}, and the first terms of Equation~\eqref{eq:mx-B-up} and Equation~\eqref{eq:mx-C-low} \emph{transition terms}. In every lower or upper term, the selected point lies to the right of the previous floor and the previous ceiling.

    We process the points of $P$ in increasing order of abscissa. When we process a point $u$, we compute the entries $\mathsf X(p,q)$ with $\max\{p_x,q_x\}=u_x$, first in table~$\PA$, then in table~$\PB$, and then in table~$\PC$. Every lower or upper term refers to an entry whose floor and ceiling lie to the left of $u$, and every transition term refers to the entry of the previous table with the same floor and ceiling; hence these entries have already been computed.

    For every table $\mathsf X$ and every point $v$, we store the row $\mathsf X(v,\cdot)$ in a balanced binary search tree whose keys are the ordinates of the ceilings, and the column $\mathsf X(\cdot,v)$ in a balanced binary search tree whose keys are the ordinates of the floors. Every node stores the maximum of the values in its subtree. Then every inner maximum in Equations~\eqref{eq:mx-A-up}--\eqref{eq:mx-C-low} is an \emph{interval maximum query}, that is, the maximum of the values of the keys in an interval, and it takes $O(\log n)$ time. For example, the inner maximum of Equation~\eqref{eq:mx-A-up} is an interval maximum query on the row $\PA(p,\cdot)$ over the keys in interval $[p_y,q_y)$. We insert every entry into its row and its column after computing it, and the diagonal entries of $v$ when we process $v$. Hence, when we process $u$, the trees contain only entries whose floor and ceiling lie at $u$ or to the left of $u$, and the strict inequalities on the keys exclude $u$ as the previous floor or ceiling. Therefore, the conditions $s_x<q_x$ and $r_x<p_x$ hold automatically.

    For nonempty $P$, let
    \[
        \mathrm{OPT}(P):=\max\Bigl\{1,\ \max_{q_x<p_x}\PB(p,q),\ \max_{p\ne q}\PC(p,q)\Bigr\}.
    \]
    An entry $\PB(p,q)$ with $q_x<p_x$ corresponds to the case $b=c=p$; an entry $\PC(p,q)$ with $p\neq q$ corresponds to the case $b_x<c_x$, where $c$ is the rightmost of $p$ and $q$. The algorithm returns $\max\{\mathrm{OPT}(P),\mathrm{OPT}(P')\}$. If $P=\varnothing$, then it returns zero.

    \begin{proof}[Proof of Theorem~\ref{thm:maxrch}]
        Let $P\neq\varnothing$. By Proposition~\ref{prop:ext}, it suffices to show that the algorithm returns the size of a largest subset of $P$ in rectilinear convex position. Consider a sequence of terms that starts at a diagonal entry and attains a finite entry, and let $S$ be the set of selected points. Since every lower or upper term selects a point to the right of the previous floor and ceiling, the entry equals $|S|$, and the first selected point is the leftmost point of $S$, which is $1$-extremal. A point selected by Equation~\eqref{eq:mx-A-up} lies above the points selected before, so it is $4$-extremal, and a point selected by Equation~\eqref{eq:mx-A-low} or Equation~\eqref{eq:mx-B-low} lies below them, so it is $1$-extremal. From phase~$\PB$ on, the ceilings descend and the floors stay below the ceiling, so a point selected by an upper term of phase~$\PB$ or~$\PC$ is $3$-extremal; symmetrically, a point selected by a lower term of phase~$\PC$ is $2$-extremal. Hence $S$ is in rectilinear convex position. Conversely, since $\mathrm{OPT}(P)\ge1$, it suffices to consider a set $S$ in rectilinear convex position with $|S|\ge2$. We assume, replacing $P$ and $S$ by $P'$ and $S'$ if necessary, that $\RCH(S)$ is vertically separable. We select the points of $S$ in increasing order of abscissa, those of the lower chain by lower terms and those of the upper chain by upper terms, starting at $\PA(a,a)$, or at $\PB(d,d)$ if $a=d$, and using the transition terms after the selections of $d$ and $b$. By the monotonicity of the ordinates along the chains, every term applies; in phase~$\PB$, the floor lies in $Q_3(q)$ for every selected ceiling $q$, because $q$ is not a pinched point, so it is not $1$-extremal, and the floor is the bottommost selected point. The last entry appears in the definition of $\mathrm{OPT}(P)$, so $\mathrm{OPT}(P)\ge|S|$.

        For the running time, we sort the points of $P$ by abscissa and by ordinate in $O(n\log n)$ time. The algorithm uses $6n$ trees, with $O(n^2)$ keys in total, and each of the $O(n^2)$ entries is computed with a constant number of interval maximum queries and two insertions, each in $O(\log n)$ time. To report a solution, we store with every entry a term and an entry that attain its maximum, and we follow the stored entries backwards in $O(n)$ time.
    \end{proof}

\subsection{The most-likely hull}\label{subsec:mlrch-sweep}

    A region $R$ is an \emph{induced hull} if $R=\RCH(S)$ for some $S\subseteq P$. The \emph{likelihood} of $R$ is
    \begin{equation}\label{eq:L(R)_definition}
        \calL(R):=\pr[\RCH(\calS)=R]=\sum_{S\subseteq P:\ \RCH(S)=R}\pr[\calS=S].
    \end{equation}

    The \MostLikelyRCH{} problem asks for an induced hull of maximum likelihood. The following lemma is a consequence of Proposition~\ref{prop:ext} and Equation~\eqref{eq:realization-probability}. Its formula is the same as the one used by Suri et al.~\cite{Suri2013} for the convex hull: the points on the boundary must be present, the points outside the hull must be absent, and the points in the interior do not matter.

    \begin{lemma}\label{lem:likelihood-factorization}
        An induced hull $R$ is realized by exactly the sets $S$ with $P\cap\partial R\subseteq S\subseteq P\cap R$. Consequently,
        \begin{equation}\label{eq:likelihood-factorization}
            \calL(R)=\prod_{p\in P\cap\partial R}\pi(p)\prod_{p\in P\setminus R}\bar\pi(p).
        \end{equation}
    \end{lemma}

    We use the sets $P_1$ and $P_2$ and the function $\tilde\Phi$ of Subsection~\ref{subsec:sweep}. If $P_1\not\subseteq R$, then $\calL(R)=0$. Otherwise, dividing each factor of Equation~\eqref{eq:likelihood-factorization} by $\bar\pi(p)$ for $p\in P_2$ and taking logarithms, we obtain
    \begin{equation}\label{eq:loglike_def}
        \log\calL(R)=\log\tilde\Phi(\R^2)+\sum_{p\in P_2\cap\mathring R}\win(p)+\sum_{p\in P_2\cap\partial R}\wbd(p),
    \end{equation}
    where
    \begin{equation}\label{eq:weights}
        \win(p)=-\log\bar\pi(p),\qquad \wbd(p)=\log\frac{\pi(p)}{\bar\pi(p)}.
    \end{equation}
    Note that $\win(p)\ge0$ and $\win(p)-\wbd(p)=-\log\pi(p)\ge0$.

    \begin{definition}\label{def:two-weight}
        Assume that every point $p\in P$ has an interior weight $\win(p)$ and a boundary weight $\wbd(p)$. The \emph{score} of an induced hull $R$ is
        \[
            \score(R):=\sum_{p\in P\cap\mathring R}\win(p)+\sum_{p\in P\cap\partial R}\wbd(p),
        \]
        and the score of the empty hull is zero. The weights are \emph{interior-dominant} if $\win(p)\ge\max\{0,\wbd(p)\}$ for every $p\in P$. The \TwoWeightRCH{} problem asks for an induced hull of maximum score.
    \end{definition}

    If $P_1=\varnothing$, then the \MostLikelyRCH{} problem reduces to the \TwoWeightRCH{} problem with the interior-dominant weights as in Equation~\eqref{eq:weights}. We handle the case $P_1\neq\varnothing$ at the end of this subsection.

    For an abscissa $x$ and a set $I$ of ordinates, let
    \[
        W_x(I):=\sum_{t\in P:\ t_x>x,\ t_y\in I}\win(t).
    \]
    If $I$ is an interval, then we call the set $(x,\infty)\times I$ a \emph{strip}, and $W_x(I)$ is its weight. Before the dynamic program, we compute once the sum of $\win(t)$ over the points $t$ with $t_x>x'$ and $t_y\ge y'$, for every abscissa $x'$ and every ordinate $y'$ of a point. For a fixed $x'$, in decreasing order of $y'$, each sum is the previous one plus at most one weight, so this preprocessing takes $O(n^2)$ time (see also O'Rourke~\cite{ORourke1998}). Then, if $x$ is the abscissa of a point and the endpoints of $I$ are ordinates of points or $\pm\infty$, the weight $W_x(I)$ is the difference of at most two of these sums, and it takes $O(1)$ time.

       Let $R$ be an induced hull, and let $x_1<\dots<x_k$ be the abscissae of its \emph{vertices}, that is, of the points of $P\cap\partial R$. For $x_i<x<x_{i+1}$, let
    \[
        f(x):=\max\Bigl\{\min_{v_x<x}v_y,\ \min_{v_x>x}v_y\Bigr\},\qquad g(x):=\min\Bigl\{\max_{v_x<x}v_y,\ \max_{v_x>x}v_y\Bigr\},
    \]
    where $v$ ranges over the vertices. By Equation~\eqref{eq:rch-planar} and Proposition~\ref{prop:ext}, the vertical line with abscissa $x$ intersects $R$ in the segment $\{x\}\times[f(x),g(x)]$, which is empty if $f(x)>g(x)$.
    \begin{lemma}\label{lem:sections}
        Let $R$ be a vertically separable induced hull. For $1\le i<k$, let $J_i=(f(x),g(x))$, where $x_i<x<x_{i+1}$, and let $J_0=J_k=\varnothing$. Then
        \begin{equation}\label{eq:score-sections}
            \score(R)=\sum_{v\in P\cap\partial R}\wbd(v)+\sum_{i=1}^{k}\bigl(W_{x_i}(J_i)-W_{x_i}(J_{i-1})\bigr).
        \end{equation}
    \end{lemma}
    \begin{proof}
        Let $S=P\cap\partial R$, and let $b$ and $d$ be the bottommost and the topmost vertices. Since $J_0=J_k=\varnothing$, the second sum in Equation~\eqref{eq:score-sections} equals $\sum_{i=1}^{k-1}\bigl(W_{x_i}(J_i)-W_{x_{i+1}}(J_i)\bigr)$, that is, the sum of $\win(t)$ over the points $t$ such that $x_i<t_x\le x_{i+1}$ and $t_y\in J_i$ for some $i$. If $x_i<t_x<x_{i+1}$, then $t$ is not a vertex, and by general position $t_y$ differs from $f(t_x)$ and $g(t_x)$. Hence $t$ lies in the interior of $R$ if and only if $t_y\in J_i$. The points with abscissa smaller than $x_1$ or greater than $x_k$ lie outside $R$. Finally, the only point with abscissa $x_{i+1}$ is a vertex $v$, and $v_y\notin J_i$. Indeed, by Proposition~\ref{prop:ext}, $v$ is $j$-extremal for some $j$. Let $x_i<x<x_{i+1}$. If $j=1$, then $v_x\le b_x$, so $x<b_x$; since no vertex lies in $Q_3(v)$, every vertex to the left of $x$ lies above $v$, and $f(x)>v_y$. If $j=2$ and $v=b$, then $x<b_x$, and $f(x)>b_y$ because $b$ is the bottommost vertex. If $j=2$ and $v\neq b$, then $x>b_x$; since no vertex lies in $Q_4(v)$, the point $v$ is the bottommost vertex to the right of $x$, and $f(x)=v_y$, since $b$ lies to the left of $x$. The cases $j=3$ and $j=4$ are symmetric, using $g(x)$ and $d$.
    \end{proof}

   Lemma \ref{lem:sections} has a simple geometric reading. Sweep a vertical line from left to right across the hull. Between two consecutive vertices, the line meets the hull in a fixed vertical segment, and a point lies in the interior exactly when it lies inside the segment cut by the line through it. Equation \eqref{eq:score-sections} counts these points with horizontal strips that extend to infinity on the right. When the segment grows at a vertex, it adds the strip spanned by the new part. When it shrinks, it subtracts the strip spanned by the lost part. Then a point inside the hull is counted once, and any other point zero times. The segment grows at the vertices of the two left staircases, where the hull opens up, and shrinks at those of the two right staircases, where it closes. The dynamic program charges strips in the same way, but it must commit before it sees the next vertex of the other chain. It therefore charges the whole band between the floor and the ceiling, which may be larger than the actual segment, and returns the excess when the next vertex of that chain is selected. Lemma \ref{lem:exact} shows that, in the end, every point is counted as in Equation \eqref{eq:score-sections}.
    
    We evaluate Equation~\eqref{eq:score-sections} with a dynamic program that selects the vertices of the two chains in the three phases of Subsection~\ref{subsec:maxrch}. In an entry $\mathsf X(p,q)$, the points $p$ and $q$ are the floor and the ceiling. The open interval $(p_y,q_y)$ is the \emph{band} of $\mathsf X(p,q)$; it is empty if $p_y\ge q_y$. Unlike in Subsection~\ref{subsec:maxrch}, the value of $\mathsf X(p,q)$ is a partial score: it is the maximum, over the sequences of terms that lead to $\mathsf X(p,q)$, of the boundary weights of the selected points, including $p$ and $q$, plus the weights of the added strips minus those of the subtracted strips. Since a strip has no right end, this value already counts the interior weights of the points to the right of all selected points whose ordinates lie in the band; later terms subtract the weights of the points that do not lie in the interior of the hull (Lemma~\ref{lem:exact}).

\begin{figure}[ht]
        \centering
        \includegraphics[scale=1, page=6]{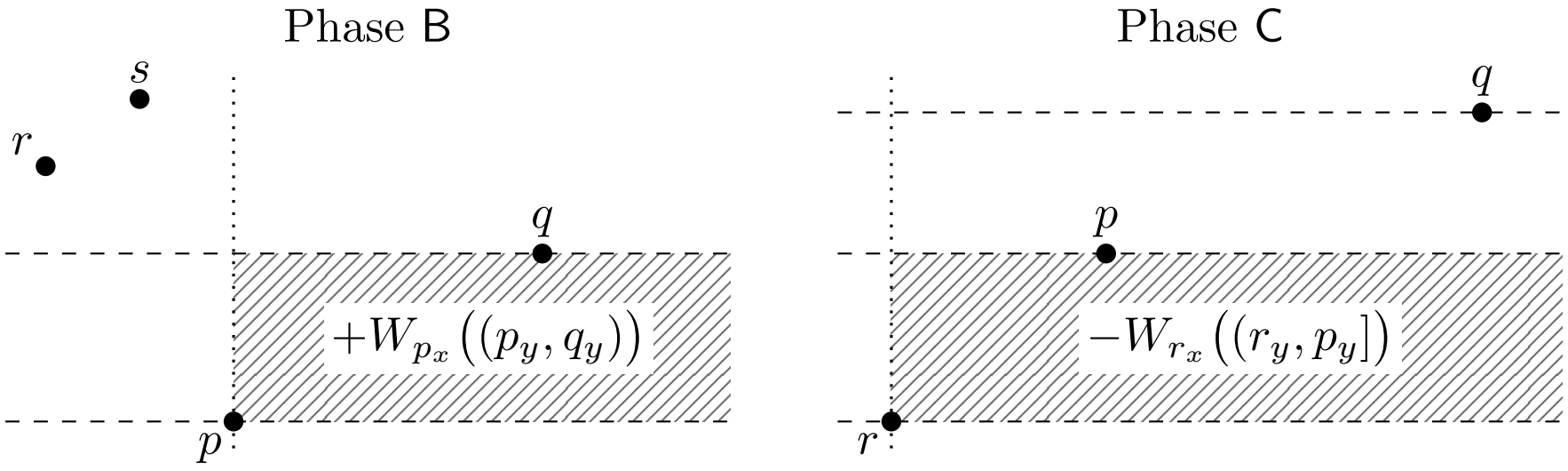}
        \caption{Two lower terms that select the floor $p$ and keep the ceiling $q$. Left: in phase~$\PB$, $r$ and $s$ are the floor and the ceiling before the selection of $q$; the band $(r_y,q_y)$ is empty, and the added strip starts at $p_x$. Right: in phase~$\PC$, the subtracted strip starts at $r_x$.}
        \label{fig:moves}
    \end{figure}

    Each lower or upper term changes the band. If the band becomes larger, then the term adds the weight of the strip whose ordinates are those added to the band; this strip starts at the abscissa of the selected point. If the band becomes smaller, then the term subtracts the weight of the strip whose ordinates are those removed from the band; this strip starts at the abscissa of the previous point of the same chain, because, from left to right, the $2$- and the $3$-staircases leave each of their points with a vertical edge. For example, if $r$ and $p$ are consecutive points of the lower chain to the right of $b$, then the $2$-staircase goes up from $r$ to the ordinate $p_y$ along the vertical line through $r$. Figure~\ref{fig:moves} shows both cases. The points of each chain are selected in increasing order of abscissa, but in phases~$\PB$ and~$\PC$ a lower term might select a point to the left of the current ceiling (Figure~\ref{fig:moves}, left).

    We set $\PA(p,p)=\PB(p,p)=\wbd(p)$ for every $p\in P$, and all other entries to $-\infty$. As before, $r$ and $s$ denote the previous floor and ceiling, the first terms of Equations~\eqref{eq:ml-B} and~\eqref{eq:ml-C} are transition terms, and the other terms are lower or upper terms. In phase~$\PA$, we use the weighted versions of Equations~\eqref{eq:mx-A-up} and~\eqref{eq:mx-A-low}:
    \begin{align}
        \PA(p,q)&=\wbd(q)+\max\bigl\{\PA(p,s)+W_{q_x}\bigl((s_y,q_y)\bigr): s\in Q_3(q),\ p_y\le s_y\bigr\}&&\text{if }p\in Q_3(q),\label{eq:ml-A-up}\\
        \PA(p,q)&=\wbd(p)+\max\bigl\{\PA(r,q)+W_{p_x}\bigl((p_y,r_y)\bigr): r\in Q_2(p),\ r_y\le q_y\bigr\}&&\text{if }q\in Q_2(p).\label{eq:ml-A-low}
    \end{align}
    In Equation~\eqref{eq:ml-A-up}, the band grows from $(p_y,s_y)$ to $(p_y,q_y)$, and the term adds the weight of the strip $(q_x,\infty)\times(s_y,q_y)$. In Equation~\eqref{eq:ml-A-low}, the term adds the weight of the strip $(p_x,\infty)\times(p_y,r_y)$.

    In phase~$\PB$, for $p_x<q_x$, we use
    \begin{equation}\label{eq:ml-B}
        \PB(p,q)=\max\left\{\begin{aligned}
            &\PA(p,q),\\
            &\wbd(p)+\max\bigl\{\PB(r,q)+W_{p_x}\bigl((p_y,\min\{r_y,q_y\})\bigr): r\in Q_2(p)\bigr\},\\
            &\wbd(q)+\max_{s\in Q_2(q)\cap(Q_1(p)\cup\{p\})}\bigl\{\PB(p,s)-W_{s_x}\bigl([\max\{p_y,q_y\},s_y)\bigr)\bigr\}
        \end{aligned}\right\}.
    \end{equation}
    The first term corresponds to $q=d$. The second term selects the new floor $p$ to the left of the ceiling $q$, and it adds the weight of the strip $(p_x,\infty)\times(p_y,\min\{r_y,q_y\})$; if $r_y\ge q_y$, then the previous band is empty, so several pinched points can be selected consecutively. The third term selects the new ceiling $q$, and it subtracts the weight of the strip $(s_x,\infty)\times[\max\{p_y,q_y\},s_y)$. If $p_y<q_y$, then this strip contains $q$, whose interior weight was added with the previous band. If $q_y<p_y$, then the new band is empty, and the term subtracts $W_{s_x}\bigl((p_y,s_y)\bigr)$, because the only point with ordinate $p_y$ is $p$, and $p_x\le s_x$. The case $s=p$ corresponds to $a=d=p$.

    In phase~$\PC$, for $p_y<q_y$, we use
    \begin{equation}\label{eq:ml-C}
        \PC(p,q)=\max\left\{\begin{aligned}
            &\PB(p,q),\\
            &\wbd(p)+\max\bigl\{\PC(r,q)-W_{r_x}\bigl((r_y,p_y]\bigr): r\in Q_3(p)\bigr\},\\
            &\wbd(q)+\max\bigl\{\PC(p,s)-W_{s_x}\bigl([q_y,s_y)\bigr): s\in Q_2(q)\bigr\}
        \end{aligned}\right\}.
    \end{equation}
    The first term corresponds to $p=b$. The second term selects the new floor $p$ above the previous floor $r$, and it subtracts the weight of the strip $(r_x,\infty)\times(r_y,p_y]$; it is used both if $p_x<q_x$ and if $q_x<p_x$. The third term, used only if $p_x<q_x$, selects the new ceiling $q$ below the previous ceiling $s$, and it subtracts the weight of the strip $(s_x,\infty)\times[q_y,s_y)$. Each subtracted strip starts at the abscissa of the previous point of the same chain, and it contains the new point, whose interior weight was added with the previous band.

    The recurrences are acyclic. We compute table~$\PA$ in increasing order of $\max\{p_x,q_x\}$, then table~$\PB$ by rows of increasing $p_x$, and finally table~$\PC$ by rows of increasing $p_y$. Within a row of $\PB$ or $\PC$, we first compute the first and second terms of all entries, and then the third terms in decreasing order of $q_y$.

    Every entry $\PB(p,q)$ with $p_x<q_x$ and $q_y<p_y$ is a \emph{candidate}; it corresponds to the case $b=c=q$, and its band is empty. Every finite entry $\PC(p,q)$ also gives a candidate, in which $c$ is the rightmost of $p$ and $q$, the other chain is completed by $c$, and the remaining band is subtracted. Then, the actual value of a candidate $\PC(p,q)$ is
    \begin{equation}\label{eq:ml-close}
        \PC(p,q)-W_{\min\{p_x,q_x\}}\bigl((p_y,q_y)\bigr).
    \end{equation}
    The algorithm returns the maximum of zero, $\wbd(p)$ for every $p\in P$, and all candidates for $P$ and $P'$.

\begin{figure}[ht]
        \centering
        \includegraphics[scale=1, page=7]{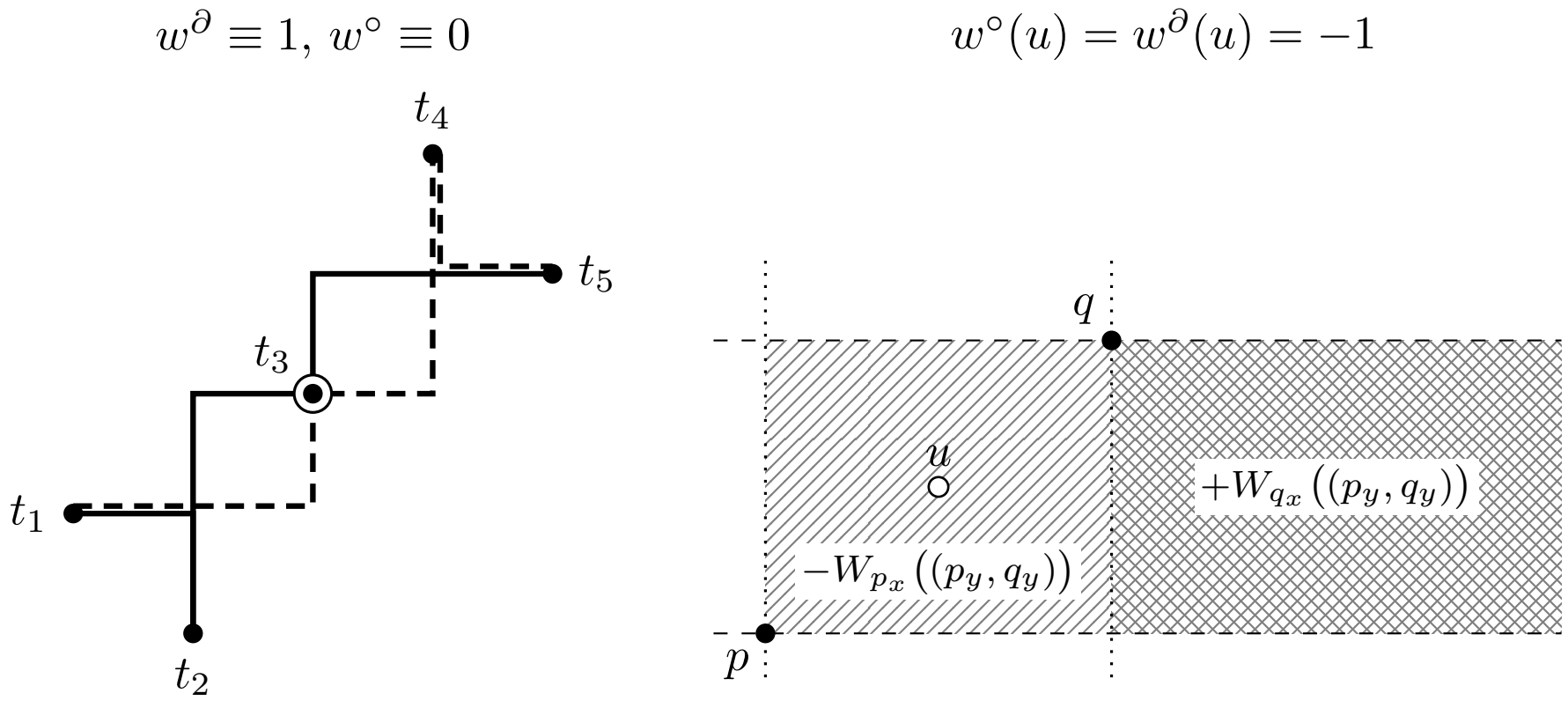}
        \caption{The two derivations described in the text. Left: $t_1=(0,1)$, $t_2=(1,0)$, $t_3=(2,2)$, $t_4=(3,4)$, and $t_5=(4,3)$, with the lower chain (solid) and the upper chain (dashed) of the derivation; $t_3$ lies on both chains. Right: $p=(0,0)$, $u=(1,1)$, and $q=(2,2)$, with the strip added at $q_x$ and the strip subtracted at $p_x$.}
        \label{fig:counterexamples}
    \end{figure}

    The dynamic program is designed for vertically separable hulls, but it does not enforce vertical separability, since doing so would be costly in time and space. Hence, if the selected points are not vertically separable, then the dynamic program might, for instance, select a point twice (Figure~\ref{fig:counterexamples}). Nevertheless, the selected points are always in rectilinear convex position (Lemma~\ref{lem:rcp}). Interior dominance is enough to guarantee optimality (Lemma~\ref{lem:no-overcounting} and Theorem~\ref{thm:two-weight-rch}).

    A \emph{derivation} of a candidate is a sequence of entries that starts at a diagonal entry and ends at the entry of the candidate, such that every entry is obtained from the previous one by a term of Equations~\eqref{eq:ml-A-up}--\eqref{eq:ml-C}. If the candidate is given by an entry of table~$\PC$, then we regard Equation~\eqref{eq:ml-close} as the last term of the derivation. A point is \emph{selected} by the derivation if it is the point of the diagonal entry or the point selected by a lower or an upper term. For every point $t\in P$, let $v(t)$ be the number of times that the derivation adds $\wbd(t)$. Every lower term selects a point to the right of the previous floor, and every upper term selects a point to the right of the previous ceiling; hence $v(t)\in\{0,1,2\}$. Let $m(t)\in\{-1,0,1\}$ be the number of strips added by the derivation that contain $t$ minus the number of strips subtracted by the derivation that contain $t$. The \emph{value} of the derivation is
    \begin{equation}\label{eq:path-value}
        \sum_{t\in P}\bigl(v(t)\,\wbd(t)+m(t)\,\win(t)\bigr).
    \end{equation}
    The value of a finite candidate is the maximum value of its derivations. If we store with every entry a term and an entry that attain its maximum, then a derivation of maximum value can be recovered in $O(n)$ time.

    \begin{lemma}\label{lem:exact}
        Let $R$ be a vertically separable induced hull with at least two vertices. Then some derivation of a candidate has value $\score(R)$.
    \end{lemma}
    \begin{proof}
        Let $S=P\cap\partial R$, and let $x_1<\dots<x_k$ be the abscissae of the vertices of $R$. By Proposition~\ref{prop:ext}, $R=\RCH(S)$ and $S=\ext(S)$. We use the lower and the upper chains of $S$ (Subsection~\ref{subsec:maxrch}), with every pinched point in the lower chain, and we regard $c$ as the last point of both chains. Let $x_{k+1}=+\infty$. We say that an interval $J$ is \emph{charged} between $x_i$ and $x_{i+1}$ if every point $t$ with $x_i<t_x\le x_{i+1}$ satisfies $m(t)=1$ if $t_y\in J$, and $m(t)=0$ otherwise. By the proof of Lemma~\ref{lem:sections}, the second sum in Equation~\eqref{eq:score-sections} is the sum of $\win(t)$ over the points $t$ with $x_i<t_x\le x_{i+1}$ and $t_y\in J_i$ for some $i$. Every strip starts at the abscissa of a selected point, so no strip contains a point $t$ with $t_x\le x_1$. Hence, by Equation~\eqref{eq:path-value}, it suffices to give a derivation that selects every vertex exactly once, selects no other point, and charges $J_i$ between $x_i$ and $x_{i+1}$ for $1\le i\le k$.

        \emph{Phase~$\PA$.} If $a\neq d$, then we start at $\PA(a,a)$, we select the vertices with abscissae at most $d_x$ in increasing order of abscissa by Equations~\eqref{eq:ml-A-up} and~\eqref{eq:ml-A-low}, and we use the first term of Equation~\eqref{eq:ml-B}. If $a=d$, then we start at $\PB(d,d)$. No later term adds or subtracts a strip that starts to the left of $d_x$. Let $x_i<d_x$, and let $p$ and $q$ be the floor and the ceiling after the selection of the vertex with abscissa $x_i$. Then $p$ and $q$ are the bottommost and the topmost vertices to the left of $x_{i+1}$, so $J_i=(p_y,q_y)$. Moreover, the intervals of the strips added so far are pairwise disjoint, and their union is $(p_y,q_y)$ minus the ordinates of the selected points. Hence $J_i$ is charged between $x_i$ and $x_{i+1}$.

        \emph{Phase~$\PB$.} For consecutive points $s$ and $q$ of the upper chain with $d_x\le s_x<b_x$, we first select $q$ by the third term of Equation~\eqref{eq:ml-B}, and then we select by the second term of Equation~\eqref{eq:ml-B}, in increasing order of abscissa, the points of the lower chain with abscissae between $s_x$ and $q_x$, up to $b$. The third term subtracts, at $s_x$, the part of the band that lies above $q_y$. Each following term lowers the floor at the abscissa of the selected point, and its added strip lies below $q_y$. Hence, if $d_x\le x_i<b_x$, $p$ is the last point of the lower chain with $p_x\le x_i$, and $q$ is the first point of the upper chain with $q_x>x_i$, then $(p_y,q_y)$ is charged between $x_i$ and $x_{i+1}$. For $x_i<x<x_{i+1}$, we have $f(x)=p_y$. If $g(x)\neq q_y$, then $g(x)$ is the ordinate of a point $u$ of the lower chain with $x<u_x\le b_x$ and $u_y>q_y$; since $u$ is $1$-extremal, $u_y<p_y$, and both $J_i$ and $(p_y,q_y)$ are empty. Otherwise, $J_i=(p_y,q_y)$.

        \emph{Phase~$\PC$.} If $b=c$, then $c$ is the last ceiling selected in phase~$\PB$, and the final entry is a candidate with an empty band. Otherwise, after the selection of $b$, the ceiling is the first point of the upper chain to the right of $b$, and we use the first term of Equation~\eqref{eq:ml-C}. We select the points of the lower chain to the left of this ceiling, and then the remaining vertices in increasing order of abscissa. Let $b_x\le x_i<c_x$, and let $p$ and $q$ be the first points of the lower and the upper chain with abscissae greater than $x_i$. For $x_i<x<x_{i+1}$, we have $f(x)=p_y$ and $g(x)=q_y$, so $J_i=(p_y,q_y)$. The second and the third terms of Equation~\eqref{eq:ml-C} subtract the strips that set these ordinates, at the abscissae of the previous points of the two chains; these strips do not overlap, because both chains end at $c$. Finally, Equation~\eqref{eq:ml-close} subtracts the remaining band, with a strip that is open at $c_y$, because $c$ lies in the strip subtracted by the term that selects $c$. Hence $J_i$ is charged between $x_i$ and $x_{i+1}$ for $b_x\le x_i\le c_x$, where $J_k=\varnothing$.
    \end{proof}

    Consider a derivation of a candidate, and let $S$ be the set of points selected by the derivation. Let $a$ be the point of the diagonal entry at which the derivation starts, and let $c$ be the rightmost of the floor and the ceiling of the candidate. The \emph{lower chain} $L$ of the derivation consists of $a$, the points selected by lower terms, and $c$. The \emph{upper chain} $U$ of the derivation consists of $a$, the points selected by upper terms, and $c$. Every lower or upper term selects a point to the right of the previous point of the same chain. Hence the abscissae increase along each chain, and $a$ and $c$ are the leftmost and the rightmost points of $S$.

    The \emph{descending part} of $L$ consists of $a$ and the floors selected in phases~$\PA$ and~$\PB$, and the \emph{ascending part} of $L$ consists of the other points of $L$. The \emph{ascending part} of $U$ consists of $a$ and the ceilings selected in phase~$\PA$, and the \emph{descending part} of $U$ consists of the other points of $U$. In each chain, the points of the first part lie to the left of the points of the second part. By Equations~\eqref{eq:ml-A-up}--\eqref{eq:ml-C}, the ordinates decrease along the descending parts and increase along the ascending parts. Hence every point of the descending part of $L$ lies below $a$ or is $a$, and every point of the ascending part of $L$ lies below $c$ or is $c$. Analogously, every point of the ascending part of $U$ lies above $a$ or is $a$, and every point of the descending part of $U$ lies above $c$ or is $c$.

    The proof of Theorem~\ref{thm:maxrch} shows that the points selected by Equations~\eqref{eq:mx-A-up}--\eqref{eq:mx-C-low} are in rectilinear convex position. The next lemma shows the same property for derivations. Its proof is longer, because a lower term might select a point to the left of the current ceiling.

    \begin{lemma}\label{lem:rcp}
        For every derivation of a candidate, the set $S$ of selected points is in rectilinear convex position.
    \end{lemma}
    \begin{proof}
        We show that every point of $S$ has an open quadrant that contains no point of $S$. The points $a$ and $c$ are the leftmost and the rightmost points of $S$, so $Q_2(a)$ and $Q_1(c)$ contain no point of $S$. We use two properties of Equations~\eqref{eq:ml-A-up}--\eqref{eq:ml-C}. First, every upper term selects a point to the right of the current floor. Second, every lower term of phase~$\PB$ selects a point to the left of the current ceiling.

        Let $p\neq a$ be a point of the descending part of $L$, and let $q\neq c$ be a point of the descending part of $U$ with $q_x<p_x$. We first show that $q_y>p_y$. If $q$ is selected after $p$, then the floor at that moment is $p$ or a later floor, so it lies to the right of $q$. This contradicts the first property. Hence $q$ is selected before $p$. The point $q$ is selected in phase~$\PB$ or~$\PC$, and $p$ is selected in phase~$\PA$ or~$\PB$. Hence both are selected in phase~$\PB$. By the second property, the ceiling is not $q$ when $p$ is selected, because $p$ lies to the right of $q$. Hence the third term of Equation~\eqref{eq:ml-B} replaces $q$ as the ceiling before $p$ is selected. Since $q\neq a$, this term requires that $q$ lies above the floor at that moment. This floor is $a$ or a floor selected before $p$ in phase~$\PA$ or~$\PB$, so it lies above $p$. Therefore $q_y>p_y$.

        Now we show that $Q_3(p)$ contains no point of $S$. The points of $L$ to the left of $p$ belong to the descending part of $L$, so they lie above $p$. The points of the ascending part of $U$ lie above $a$ or are $a$, and $a$ lies above $p$. The points of the descending part of $U$ to the left of $p$ lie above $p$, as shown above. Analogously, $Q_1(q)$ contains no point of $S$. Indeed, the points of $U$ to the right of $q$ lie below $q$. The points of the ascending part of $L$ lie below $c$ or are $c$, and $c$ lies below $q$. The points of the descending part of $L$ to the right of $q$ lie below $q$, as shown above.

        It remains to consider the points of the ascending parts other than $a$ and $c$. Let $u$ be such a point of $U$. The points of $U$ to the left of $u$ lie below $u$. The points of the descending part of $L$ lie below $a$ or are $a$, so they lie below $u$. Hence only points of the ascending part of $L$ can lie in $Q_2(u)$. Analogously, if $\ell$ is such a point of $L$, then only points of the ascending part of $U$ can lie in $Q_4(\ell)$. Now assume that $\ell\in Q_2(u)$, or, equivalently, $u\in Q_4(\ell)$. Then $\ell_x<u_x$ and $a_y<u_y<\ell_y<c_y$. The points of $L$ to the left of $\ell$ lie below $\ell$, since $a_y<\ell_y$. The points of $U$ to the left of $\ell$ lie to the left of $u$, so they lie below $u$. Hence $Q_2(\ell)$ contains no point of $S$. Analogously, the points of $U$ to the right of $u$ lie above $u$, since $u_y<c_y$, and the points of $L$ to the right of $u$ lie to the right of $\ell$, so they lie above $\ell$. Hence $Q_4(u)$ contains no point of $S$. We conclude that $Q_2(u)$ or $Q_4(u)$ contains no point of $S$, and that $Q_4(\ell)$ or $Q_2(\ell)$ contains no point of $S$.
    \end{proof}

    \begin{lemma}\label{lem:no-overcounting}
        For interior-dominant weights, the value of every derivation of a candidate is at most the score of the rectilinear convex hull of its selected points.
    \end{lemma}
    \begin{proof}
        See~\ref{app:mult}.
    \end{proof}

    Recall from Definition~\ref{def:two-weight} that the weights are interior-dominant if $\win(p)\ge0$ and $\win(p)\ge\wbd(p)$ for every $p\in P$, both conditions are necessary for Lemma~\ref{lem:no-overcounting} to hold. Figure~\ref{fig:counterexamples} shows two derivations whose value exceeds the maximum score; in both, the selected points are not vertically separable. In Figure~\ref{fig:counterexamples} (left), $\wbd\equiv1$ and $\win\equiv0$, and the derivation
    \[
        \PA(t_1,t_1)\to\PA(t_2,t_1)\to\PA(t_2,t_3)\to\PA(t_2,t_4)\to\PB(t_2,t_4)\to\PB(t_2,t_5)\to\PC(t_2,t_5)\to\PC(t_3,t_5),
    \]
    followed by Equation~\eqref{eq:ml-close}, selects $t_3$ twice, first as a ceiling and then as a floor. Its value is $6$, whereas every induced hull has score at most $5$. Hence the condition $\wbd\le\win$ is needed. In Figure~\ref{fig:counterexamples} (right), $\win(u)=\wbd(u)=-1$, and all other weights are zero. The derivation 
    \[
    \PA(p,p)\to\PA(p,q)\to\PB(p,q)\to\PC(p,q),
    \]
    followed by Equation~\eqref{eq:ml-close}, adds the strip that starts at $q_x$ and subtracts the strip that starts at $p_x$. Only the subtracted strip contains $u$, so the value is $1$, whereas every induced hull has score at most $0$. Hence the condition $\win\ge0$ is needed. Since the weights $\wbd\equiv1$ and $\win\equiv0$ of the \MaxRCH{} problem are not interior-dominant, we solve this problem with the algorithm of Subsection~\ref{subsec:maxrch}.

    \begin{theorem}\label{thm:two-weight-rch}
        For $n$ points in general position, the \TwoWeightRCH{} problem with interior-dominant weights can be solved in $O(n^2\log n)$ time and $O(n^2)$ space.
    \end{theorem}
    \begin{proof}
        By  González-Aguilar et al.~\cite[Lemma~2.11]{Gonzalez2021} and Lemma~\ref{lem:exact}, for every induced hull $R$ with at least two vertices, some derivation of a candidate for $P$ or for $P'$ has value $\score(R)$. The induced hulls with fewer vertices have scores zero and $\wbd(p)$, $p\in P$. By Lemma~\ref{lem:no-overcounting}, every candidate is at most the score of an induced hull. Hence the algorithm returns the maximum score. A direct evaluation of the recurrences takes $O(n^3)$ time. In~\ref{app:eval}, we evaluate them in $O(n^2\log n)$ time and $O(n^2)$ space, without using any property of the weights.
    \end{proof}

    Assume now that $P_1\neq\varnothing$. Let $\score_2$ denote the score with the weights in Equation~\eqref{eq:weights} on the points of $P_2$ and zero weights on the points of $P_1$. By Equations~\eqref{eq:likelihood-factorization} and~\eqref{eq:loglike_def},
    \[
        \calL(R)=[P_1\subseteq R]\,\tilde\Phi(\R^2)\,\exp\bigl(\score_2(R)\bigr),
    \]
    where $[A]$ is $1$ if $A$ holds and $0$ otherwise. We maximize the pair $(|P_1\cap R|,\score_2(R))$ in lexicographic order; the maximum of its first coordinate is $|P_1|$, attained by $\RCH(P)$, so the maximizers of the pair maximize the likelihood. To this end, we assign to each point of $P_1$ the interior weight and the boundary weight $(1,0)$, and to each point $p\in P_2$ the interior weight $(0,\win(p))$ and the boundary weight $(0,\wbd(p))$. These weights are interior-dominant in lexicographic order. 
    
    The proofs of this section only add, subtract, and compare weights, so Theorem~\ref{thm:two-weight-rch} applies to these weights. Equivalently, the second coordinate can be stored as its exponential, with multiplications and divisions instead of additions and subtractions. This proves Theorem~\ref{thm:most-likely-rch}.

\section{Hardness in higher dimensions}\label{sec:4}

Suri et al.~\cite{Suri2013} proved that computing a most-likely convex hull is NP-hard in every dimension $d\ge3$, and Agrawal et al.~\cite{Agrawal2020} proved the same for the most-likely skyline. In this section, we show that the same holds for the rectilinear convex hull.

The idea of the reduction is the following. We place the points of a skyline instance inside a cube, and we add a few points with probability one outside the cube, near its vertices. These points are present in every realization of positive probability, and they fix the hull in every orthant direction except the negative one. What remains to be decided is the union of the closed negative orthants of the present points, that is, the set of points that are coordinatewise at most some present point. The present points on the boundary of this union are those dominated by no other present point, and they form the skyline of the realization. Hence, for these instances, a most-likely rectilinear convex hull is the same as a most-likely skyline (Subsection~\ref{sec:hardness-frames}), and the hardness results of Agrawal et al.~\cite{Agrawal2020} carry over (see Subsection~\ref{sec:hardness-skylines}). Before giving the details, we fix the notation in $\R^d$, and we check that the likelihood factorization of Section~\ref{sec:mlrch} still holds.

Let $d\ge2$. We use the sign vectors $\Sigma_d$, the notation $\sigma^+$ and $\sigma^-$, and the open orthants $Q_\sigma(p)$ of Subsection~\ref{subsec:higher}. For a finite set $S\subset\R^d$, we write $M_\sigma(S):=\bigcup_{p\in S}\overline{Q_\sigma(p)}$, and the rectilinear convex hull of $S$ is $\RCH(S):=\bigcap_{\sigma\in\Sigma_d}M_\sigma(S)$. For $d=2$, the quadrants $Q_1,Q_2,Q_3,Q_4$ of Subsection~\ref{subsec:notation} are the orthants of the sign vectors $(+,+)$, $(-,+)$, $(-,-)$, and $(+,-)$, respectively. As in the plane, a point $p\in S$ is \emph{$\sigma$-extremal} if $Q_{-\sigma}(p)\cap S=\varnothing$, and \emph{extremal} if it is $\sigma$-extremal for some $\sigma$. By $\ext(S)$ we denote the set of extremal points of $S$. A set $P\subset\R^d$ is in \emph{general position} if no two of its points share a coordinate. The following lemma is the $d$-dimensional version of the likelihood factorization of Section~\ref{sec:mlrch}.

\begin{lemma}\label{lem:likelihood-d}
Let $P\subset\R^d$ be in general position, and let $R$ be an induced rectilinear convex hull of $P$. For every realization $S\subseteq P$, we have $\RCH(S)=R$ if and only if $P\cap\partial R\subseteq S\subseteq P\cap R$, and in this case $P\cap\partial R=\ext(S)$. Consequently,
\[
   \calL(R)=\prod_{p\in P\cap\partial R}\pi(p)\prod_{p\in P\setminus R}\bar\pi(p).
\]
\end{lemma}
\begin{proof}
Proposition~\ref{prop:ext} and Lemma~\ref{lem:likelihood-factorization} use only the sets $M_i(S)$, the closed quadrants, and general position. They hold verbatim in $\R^d$ if the four closed quadrants are replaced by the $2^d$ closed orthants, $i$-extremal points by $\sigma$-extremal points, and the horizontal and vertical lines through a point by the $d$ axis-parallel hyperplanes through it.
\end{proof}

We now make the problem precise from the point of view of complexity. The decision version of $\MostLikelyRCH$ asks, given $P$, the probabilities $\pi$, and a rational threshold $\lambda$, whether some induced rectilinear convex hull $R$ of $P$ satisfies $\calL(R)\ge\lambda$. In this section, coordinates, existence probabilities, and thresholds are rational numbers encoded in binary, and running times are measured in the total encoding length. As everywhere in the paper, the points are in general position, so Lemma~\ref{lem:likelihood-d} applies to every instance.

Next, we recall the skyline problem, following Agrawal et al.~\cite{Agrawal2020}. For $p,q\in\R^d$, $p=(p_1,p_2,\dots,p_d)$, $q=(q_1,q_2,\dots,q_d)$, we say that $q$ \emph{dominates} $p$ if $p_i<q_i$ for every $i=1,\dots,d$. The \emph{skyline} $\operatorname{Sky}(S)$ of a finite set $S\subset\R^d$ is the set of points of $S$ dominated by no other point of $S$. Equivalently, a point $p\in S$ belongs to $\operatorname{Sky}(S)$ exactly when its positive orthant $Q_{\sigma^+}(p)$ contains no point of $S$, that is, when it is $\sigma^-$-extremal. In the plane, $\operatorname{Sky}(S)$ is the set of $3$-extremal points of $S$, the points on its $3$-staircase. Let $P\subset\R^d$ be a finite set whose points are present independently, each point $p$ with probability $\pi(p)$. A \emph{candidate skyline} is a set $K\subseteq P$ in which no point dominates another. It is the skyline of the present points exactly when every point of $K$ is present and every point of $P\setminus K$ dominated by no point of $K$ is absent. Hence this happens with probability
\[
   \operatorname{PrSky}(K):=\prod_{p\in K}\pi(p)\prod_{q}\bar\pi(q),
\]
where the second product is over the points $q\in P\setminus K$ dominated by no point of $K$. The \emph{most-likely skyline problem} asks for a candidate skyline of maximum probability.\label{nt:sky} Note the similarity with Lemma~\ref{lem:likelihood-d}: the points of $K$ play the role of the boundary points, and the undominated points of $P\setminus K$ play the role of the points outside the hull.

\subsection{Frame points and skylines}\label{sec:hardness-frames}

\begin{figure}[ht]
    \centering
    \includegraphics[scale=1, page=8]{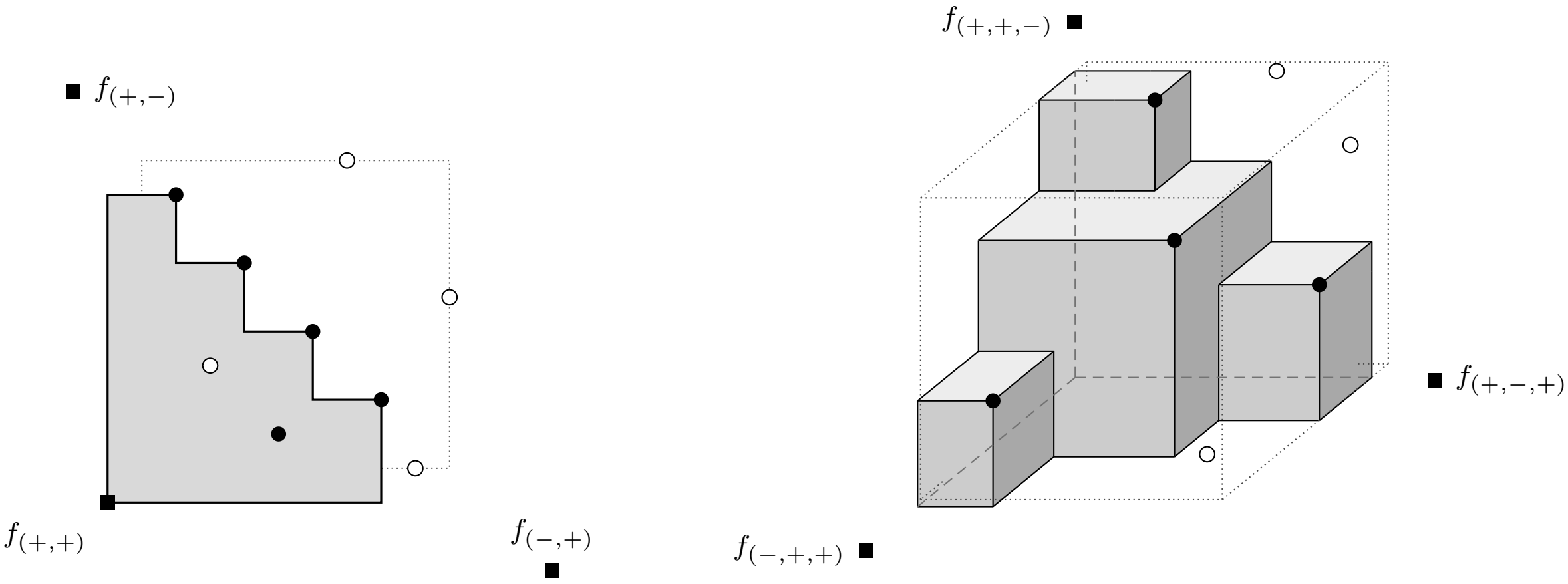}
    \caption{Frame points in the plane (left) and a sketch in $\R^3$ (right), where only three of the seven frame points are drawn. Frame points (black squares) have probability one; filled points are present and hollow points are absent. Left: $m_-=3$, $m_+=12$, and $\#(+,+)=1$, $\#(+,-)=2$, $\#(-,+)=3$; the frame points are $f_{(+,+)}=(3-1,3-1)=(2,2)$, $f_{(+,-)}=(3-2,12+2)=(1,14)$, and $f_{(-,+)}=(12+3,3-3)=(15,0)$. The hull is the gray region, whose lower-left corner is $f_{(+,+)}$, together with the isolated frame points $f_{(+,-)}$ and $f_{(-,+)}$, and the present points of $P$ on its boundary form $\operatorname{Sky}(S)$. For other numberings, a frame point may be joined to the region by a segment. Right: $f_{(+,+,+)}$ lies behind the gray region, where the dashed edges meet.}
    \label{fig:frames}
\end{figure}

Let $P\subset\R^d$ be finite, nonempty, and in general position, and let $m_-$ and $m_+$ be the smallest and the largest coordinate of a point of $P$, so that $P$ lies in the cube $[m_-,m_+]^d$. We add one \emph{frame point} for every sign vector $\sigma\neq\sigma^-$. We number these $2^d-1$ sign vectors from $1$ to $2^d-1$ in decreasing lexicographic order, with $+$ before $-$, and write $\#(\sigma)$ for the number of $\sigma$. For $d=2$ this gives $\#(+,+)=1$, $\#(+,-)=2$, $\#(-,+)=3$, and for $d=3$ it gives $\#(+,+,+)=1$, $\#(+,+,-)=2$, $\#(+,-,+)=3$, and so on up to $\#(-,-,+)=7$. Any numbering by distinct positive integers would also work. Let $f_\sigma$ be the point whose $i$-th coordinate is
\[
   (f_\sigma)_i:=
   \begin{cases}
      m_--\#(\sigma), & \text{if } \sigma_i=+,\\
      m_++\#(\sigma), & \text{if } \sigma_i=-,
   \end{cases}
   \qquad i=1,\dots,d.
\]
We denote the set of frame points by $P_F$.\label{nt:frame} Let $v_\sigma$ be the vertex of the cube whose $i$-th coordinate is $m_-$ if $\sigma_i=+$ and $m_+$ if $\sigma_i=-$. Then $f_\sigma$ is obtained from $v_\sigma$ by moving $\#(\sigma)$ units away from the cube along every axis. Since $\sigma\neq\sigma^-$, every vertex of the cube except the top vertex $v_{\sigma^-}=(m_+,\dots,m_+)$ receives one frame point. In the plane, these are the lower-left, the upper-left, and the lower-right corners of the square (Figure~\ref{fig:frames}, left). In $\R^3$, they are the seven vertices other than the top one, including the three vertices with two coordinates equal to $m_+$ (Figure~\ref{fig:frames}, right).

Every point of $P$ lies in the open orthant $Q_\sigma(f_\sigma)$. Indeed, if $\sigma_i=+$, its $i$-th coordinate is at least $m_->(f_\sigma)_i$, and if $\sigma_i=-$, it is at most $m_+<(f_\sigma)_i$. This is the property that makes the frame points fix the hull in the direction $\sigma$. The shifts $\#(\sigma)$ play two roles. They are positive, which gives the strict inequalities even for the points with a coordinate equal to $m_-$ or $m_+$. They are pairwise distinct, so on each axis the coordinates of the frame points are pairwise distinct and lie outside $[m_-,m_+]$. Hence $P\cup P_F$ is in general position.

The next lemma makes precise the claim that the frame points fix the hull in every direction except the negative one.

\begin{lemma}\label{lem:frames}
Let $P\subset\R^d$ be finite, nonempty, and in general position, and let $P_F$ be its frame points. For every $S\subseteq P$,
\begin{enumerate}[label=\textup{(\roman*)}]
    \item $\ext(S\cup P_F)=P_F\cup\operatorname{Sky}(S)$, i.e., the extremal points of $S\cup P_F$ are the frame points and the skyline of $S$;
    \item a point $q\in P$ lies outside $\RCH(S\cup P_F)$ if and only if $q\notin S$ and no point of $S$ dominates $q$.
\end{enumerate}
Consequently, if every frame point has probability one, then $\RCH(S\cup P_F)\mapsto\operatorname{Sky}(S)$ is a bijection from the induced hulls of $P\cup P_F$ of positive likelihood onto the candidate skylines of $P$ of positive probability, and the likelihood of each hull equals the probability of its skyline.
\end{lemma}

\begin{proof}
Write $S_F:=S\cup P_F$, and let $q\in P$. For every $\sigma\neq\sigma^-$, the point $q$ lies in $Q_\sigma(f_\sigma)$, or equivalently $f_\sigma\in Q_{-\sigma}(q)$. We use these two relations in turn.

The first relation gives $\overline{Q_\sigma(q)}\subseteq\overline{Q_\sigma(f_\sigma)}$. Hence, for every $\sigma\neq\sigma^-$, the set $M_\sigma(S_F)$ is the union of the closed orthants $\overline{Q_\sigma(f)}$, $f\in P_F$; it does not depend on $S$, and it contains $P$. Therefore $q$ lies in $\RCH(S_F)$ if and only if it lies in $M_{\sigma^-}(S_F)$, the union of the closed negative orthants of the points of $S_F$. Every frame point has a coordinate smaller than $m_-$, so its closed negative orthant contains no point of $P$. For a point $p\in S$ with $p\neq q$, general position shows that $q\in\overline{Q_{\sigma^-}(p)}$ if and only if $p$ dominates $q$. This proves~(ii).

The second relation shows that a point $q\in S$ is not $\sigma$-extremal in $S_F$ for $\sigma\neq\sigma^-$. It is $\sigma^-$-extremal if and only if its positive orthant $Q_{\sigma^+}(q)$ contains no point of $S_F$. As we saw, no frame point lies there, so this happens if and only if no point of $S$ dominates $q$, that is, if and only if $q\in\operatorname{Sky}(S)$. Finally, every frame point $f_\sigma$ is $\sigma$-extremal. Indeed, the open orthant $Q_{-\sigma}(f_\sigma)$ contains no point of $P$, since $P\subset Q_\sigma(f_\sigma)$. It contains no other frame point $f_\tau$ either: take a coordinate $i$ with $\sigma_i\neq\tau_i$; if $\sigma_i=+$, then $(f_\tau)_i>m_+\ge m_->(f_\sigma)_i$, whereas the points of $Q_{-\sigma}(f_\sigma)$ have $i$-th coordinate smaller than $(f_\sigma)_i$; the case $\sigma_i=-$ is symmetric. This proves~(i).

For the last assertion, let $S\subseteq P$ and $R=\RCH(S\cup P_F)$. By Lemma~\ref{lem:likelihood-d}, applied to $P\cup P_F$, and by~(i)--(ii), $\calL(R)$ is the product of $\pi(p)$ over $p\in\operatorname{Sky}(S)$ and $\bar\pi(q)$ over the points $q\in P\setminus S$ dominated by no point of $S$; the frame points contribute~$1$. Since a point is dominated by a point of $S$ exactly when it is dominated by a point of $\operatorname{Sky}(S)$, these points $q$ are the points of $P\setminus\operatorname{Sky}(S)$ dominated by no point of $\operatorname{Sky}(S)$, and $\calL(R)=\operatorname{PrSky}(\operatorname{Sky}(S))$. Every induced hull of positive likelihood has this form, because every realization of positive probability contains $P_F$. By Lemma~\ref{lem:likelihood-d}, $R$ determines and is determined by its extremal points $P_F\cup\operatorname{Sky}(S)$, so the map is well defined and injective. Finally, a candidate skyline $K$ of positive probability satisfies $K=\operatorname{Sky}(K)$, so it is the image of $\RCH(K\cup P_F)$, whose likelihood is $\operatorname{PrSky}(K)>0$.
\end{proof}

\subsection{Hardness via skylines}\label{sec:hardness-skylines}

Agrawal et al.~\cite{Agrawal2020} computed a most-likely skyline in $O(n\log n)$ time in the plane, and they proved that the problem is NP-hard and hard to approximate in $\R^d$ for every $d\ge3$. Lemma~\ref{lem:frames} carries these results over to our problem. Only one detail needs care: their dominance is weak, that is, $p$ dominates $q$ if $p\neq q$ and $p_i\ge q_i$ for every $i$, and their points need not be in general position. We therefore move the points slightly before adding the frame points, in such a way that weak dominance becomes dominance and no candidate skyline changes.

\begin{theorem}\label{thm:hardness-via-skylines}
For every fixed $d\ge3$, $\MostLikelyRCH$ is NP-hard in $\R^d$, and its decision version is NP-complete. Moreover, for every $\varepsilon>0$, unless P${}={}$NP, no polynomial-time algorithm computes an induced rectilinear convex hull whose likelihood is at least $2^{-O(n^{1-\varepsilon})}$ times the maximum.
\end{theorem}

\begin{proof}
The decision version belongs to NP. A realization $S$ is a certificate: membership in $\RCH(S)$ and extremality are tested with the $2^d$ closed and open orthants of each point, and Lemma~\ref{lem:likelihood-d} then gives $\calL(\RCH(S))$ exactly in rational arithmetic.

For the hardness, let a set $P$ of points, with probabilities $\pi$, be an instance of the most-likely skyline problem of~\cite{Agrawal2020}. We first move the points slightly, so that they are in general position and weak dominance becomes dominance. We may assume that $|P|\ge2$. Let $\operatorname{rk}(p)$ be the rank of $p$ when the points are sorted by increasing coordinate sum, with ties broken arbitrarily, let $\Delta$ be the smallest nonzero difference between two coordinates on the same axis, and replace $p$ by $p+\operatorname{rk}(p)\,\eta\,(1,\dots,1)$, where $\eta:=\Delta/(2|P|)$. If $p$ weakly dominates $q$, then $p$ has the larger coordinate sum, so after the move $p$ dominates $q$. If neither of two points weakly dominates the other, then the coordinates in which they differ keep their order, because the displacements differ by less than $\Delta$; so neither point dominates the other after the move. Equal coordinates become distinct, because distinct points have distinct ranks. Hence the candidate skylines and their probabilities do not change.

Now we add the frame points of the moved set, each with probability one. By Lemma~\ref{lem:frames}, the induced hulls of positive likelihood correspond bijectively to the candidate skylines of $P$ of positive probability, with the same probabilities. Both instances therefore have the same positive optimum and the same answer for every threshold, and a hull whose likelihood is at least $\rho\le1$ times the optimum gives a skyline with the same guarantee. The construction takes polynomial time and adds only $2^d-1$ points, so the NP-hardness and the inapproximability of the most-likely skyline problem~\cite[Theorems~1 and~4]{Agrawal2020} carry over.
\end{proof}

\section{Conclusions}\label{sec:conclusions}

    We studied the rectilinear convex hull of uncertain points in the independent-existence model. The expected area of the random hull can be computed in optimal $O(n\log n)$ time in the plane and $O(n)$ space, and its expected volume in $O(n^{d/2})$ time and $O(n)$ space in every fixed dimension $d\ge3$. A most-likely hull can be computed in $O(n^2\log n)$ time and $O(n^2)$ space in the plane, and it is NP-hard to compute, and hard to approximate, in every fixed dimension $d\ge3$. The same picture holds for the convex hull~\cite{Suri2013} and for the skyline~\cite{Agrawal2020}: the most-likely structure is polynomial in the plane and hard from dimension three on.

    Two ideas behind these results may be useful elsewhere. The first one is the pointwise identity of Lemma~\ref{lem:pointwise}: since the four quadrants of a point are disjoint, membership of the point in the random hull splits into independent events, and an expectation over exponentially many realizations becomes the integral of a product over the grid of the points. The second one is the three-phase sweep with provisional charges. A dynamic program over the vertices of a hull does not know the hull to the right of the sweep line, but it can charge the weight of a strip to the right of a new vertex and return it when the next vertex of the chain is selected. This creates derivations that select points out of order, and the analysis of~\ref{app:mult} shows that they cannot overestimate when every point prefers to lie in the interior of the hull.

\section*{Acknowledgements}
Luis H. Herrera is partially supported by the Initiation in Research Projects Competition, year 2026, code PII26-02, Universidad Tecnológica Metropolitana, Chile. Pablo P\'erez-Lantero is partially supported by project DICYT 042632PL\_REG, Vicerrector\'ia de Investigaci\'on, Desarrollo e Innovaci\'on USACH (Chile). Carlos Seara is partially supported by project PID2023-150725NB-I00, funded by MICIU/AEI/10.13039/501100011033 of the Spanish Ministry of Science and Innovation, and by SGR 2023 (2021SGR00266) of Generalitat de Catalunya.

\section*{Declaration of competing interest}
The authors declare that they have no known competing financial interests or personal relationships that could have appeared to influence the work reported in this paper.


\section*{Declaration of generative AI and AI-assisted technologies in the writing process}
{\emergencystretch=1em
The results were developed through interactions between the authors and {\em Gilberto} (a.k.a.\ Chat{\bf G}PT) and {\em Claudia} (a.k.a.\ Claude). The paper was written by the authors with assistance from these LLMs.
\par}

\appendix
\renewcommand{\thetheorem}{\Alph{section}.\arabic{theorem}}
\setcounter{figure}{0}\setcounter{table}{0}

\section{Correctness and evaluation of the weighted recurrences}\label{app:sweep}

\subsection{Proof of Lemma~\ref{lem:no-overcounting}}\label{app:mult}

    We fix a derivation of a candidate, and we use the notation introduced before Lemma~\ref{lem:rcp}. Let $R:=\RCH(S)$. The floor and the ceiling of every entry of the derivation other than the diagonal entry are distinct. Hence $c$ is selected by exactly one term, and the boundary weights of $a$ and $c$ are added once.

    The strips added or subtracted by the terms are given in Equations~\eqref{eq:ml-A-up}--\eqref{eq:ml-close}. The transition terms add and subtract nothing. The interval of every added strip consists of ordinates that its term adds to the band, and the interval of every subtracted strip contains the ordinates that its term removes from the band.

    Let $w$ and $v$ be consecutive points of $L$ or of $U$, with $w_x<v_x$. We say that $(w,v)$ is an \emph{edge} of the chain, and its \emph{interval} is the open interval between $w_y$ and $v_y$. The edge is of \emph{type~1} if $v$ belongs to the descending part of $L$ or to the ascending part of $U$, and of \emph{type~2} otherwise. By Equations~\eqref{eq:ml-A-up}--\eqref{eq:ml-close}, every added strip is of the form $(v_x,\infty)\times I$, where $(w,v)$ is an edge of type~1 and $I$ is contained in its interval. Every subtracted strip is of the form $(w_x,\infty)\times I$, where $(w,v)$ is an edge of type~2. If the edge belongs to $L$, then $I\subseteq(w_y,v_y]$. If it belongs to $U$, then $I\subseteq[v_y,w_y)$. We draw every edge of type~1 as a horizontal segment followed by a vertical segment, and every edge of type~2 as a vertical segment followed by a horizontal segment, as in Figure~\ref{fig:counterexamples} (left). Then every strip starts at a vertical segment of a chain. Every point of the descending part of $L$ lies below $a$ or is $a$, and every point of the ascending part of $U$ lies above $a$ or is $a$. Hence the intervals of the edges of type~1 are pairwise disjoint, and none of them contains the ordinate of a point of the descending part of $L$ or of the ascending part of $U$.

    \begin{lemma}\label{lem:A-mult}
        For every $t\in P$, $v(t)+m(t)\le1$. Moreover, if $m(t)=1$, then $t$ lies in the interior of $R$.
    \end{lemma}
    \begin{proof}
        Every added strip belongs to the edge of type~1 whose last point is selected by its term. Hence the intervals of the added strips are pairwise disjoint, so every point lies in at most one added strip, and $m(t)\le1$ for every $t\in P$.

        Assume that $m(t)=1$, and let $h=t_y$. Then $t$ lies in an added strip and in no subtracted strip. Let $(w,v)$ be the edge of type~1 of the added strip. Then $v_x<t_x$, and $h$ lies in the interval of $(w,v)$. If $(w,v)$ belongs to $L$, then $v$ lies below $t$, and $a$ lies above $t$, because $a_y\ge w_y>h$. If $(w,v)$ belongs to $U$, then analogously $v$ lies above $t$ and $a$ lies below $t$. The term of the added strip adds $h$ to the band, and the band is empty at the end of the derivation. Hence a later term removes $h$ from the band, and the interval of its subtracted strip contains $h$. Let $(w',v')$ be the edge of type~2 of this strip. Since $t$ does not lie in the strip and $h\neq w'_y$, we have $t_x<w'_x$. If $(w',v')$ belongs to $L$, then $w'$ lies below $t$, and $c$ lies above $t$, because $c_y\ge v'_y\ge h$ and $c\neq t$. If $(w',v')$ belongs to $U$, then analogously $w'$ lies above $t$ and $c$ lies below $t$. Thus each open quadrant of $t$ contains one of the points $a$, $v$, $w'$, and $c$ of $S$. Hence $t$ lies in the interior of each $M_i(S)$, and thus in the interior of $R$.

        By Lemma~\ref{lem:rcp} and Proposition~\ref{prop:ext}, $P\cap\partial R=S$. Hence, if $m(t)=1$, then $t\notin S$. Therefore $v(t)+m(t)\le1$ for every $t\in P\setminus S$, and $m(t)\le0$ for every $t\in S$. Since the abscissae increase along each chain, a point is selected at most once by each chain. Hence $v(t)\in\{1,2\}$ for every $t\in S$, and it remains to show that $m(t)\le-1$ if $v(t)=2$.

        Assume that $v(t)=2$, as for $t_3$ in Figure~\ref{fig:counterexamples} (left). No lower term selects the current ceiling, and every upper term selects a point to the right of the current floor. Hence $t$ is first selected by an upper term, and it is selected by a lower term after it is no longer the ceiling. At that moment the floor lies below $t$, because every upper term requires that the previous ceiling lies above the floor. While the ordinates of the floors decrease, every floor lies below $t$, so no lower term selects $t$. Hence $t$ is selected by a lower term of phase~$\PC$, and $t_y<c_y$. Since every point of the descending part of $U$ lies above $c$ or is $c$, the point $t$ is selected by an upper term of phase~$\PA$. Thus $t\neq a$, and $t$ belongs to the ascending part of $U$. Hence $t_y$ does not lie in the interval of any edge of type~1, so no added strip contains $t$. Let $r$ be the floor before the selection of $t$ by the second term of Equation~\eqref{eq:ml-C}. This term subtracts the strip $(r_x,\infty)\times(r_y,t_y]$, which contains $t$, because $r_x<t_x$. Therefore $m(t)\le-1$.
    \end{proof}

    \begin{proof}[Proof of Lemma~\ref{lem:no-overcounting}]
        By Lemma~\ref{lem:rcp} and Proposition~\ref{prop:ext}, $P\cap\partial R=S$. Hence $\score(R)$ is the sum of $\wbd(t)$ over the points $t\in S$ and of $\win(t)$ over the points $t\in P$ in the interior of $R$. We bound the contribution $v(t)\,\wbd(t)+m(t)\,\win(t)$ of each point $t\in P$ to Equation~\eqref{eq:path-value} by its contribution to $\score(R)$. Let $t\in S$. Then $v(t)\ge1$, and $m(t)\le1-v(t)$ by Lemma~\ref{lem:A-mult}. Since $\win(t)\ge0$, the contribution of $t$ is at most
        \[
            v(t)\,\wbd(t)+\bigl(1-v(t)\bigr)\win(t)=\wbd(t)-\bigl(v(t)-1\bigr)\bigl(\win(t)-\wbd(t)\bigr),
        \]
        which is at most $\wbd(t)$, because $\win(t)\ge\wbd(t)$. Now let $t\in P\setminus S$. Then $v(t)=0$. If $m(t)=1$, then $t$ lies in the interior of $R$ by Lemma~\ref{lem:A-mult}, and the contribution of $t$ is $\win(t)$. Otherwise, $m(t)\le0$. Then the contribution of $t$ is at most zero, and its contribution to $\score(R)$ is at least zero, because $\win(t)\ge0$. Summing over all points proves the lemma.
    \end{proof}

\subsection{Evaluation in \texorpdfstring{$O(n^2\log n)$}{O(n^2 log n)} time}\label{app:eval}

    We use balanced binary search trees with lazy propagation, as the segment tree of Subsection~\ref{subsec:sweep}. The keys of a tree are abscissae or ordinates of points, and every key has a value; the value is $-\infty$ if no entry has been stored at the key. Every node stores the maximum of the values in its subtree. A tree supports the following three operations in $O(\log n)$ time: an \emph{interval maximum query}, which returns the maximum of the values of the keys in an interval; the \emph{insertion} of a value at a key; and the \emph{addition} of a number to the values of all keys in a prefix or in a suffix of the keys. For an abscissa $x$ and an ordinate $y$, let $F_x(y):=W_x\bigl((-\infty,y)\bigr)$. Both $F_x$ and $W_x$ can be computed in $O(1)$ time with the prefix sums of Subsection~\ref{subsec:mlrch-sweep}.

    We compute table~$\PA$ in increasing order of $\max\{p_x,q_x\}$, while a vertical line with abscissa $x$ sweeps the plane from left to right. Consider an entry $\PA(p,q)$ with $p\in Q_3(q)$; this entry is computed when $x=q_x$. Let $s$ be a point that attains the maximum in Equation~\eqref{eq:ml-A-up}. The only point with ordinate $s_y$ is $s$, and $s_x<x$. Hence
    \[
        \PA(p,q)=\wbd(q)+\PA(p,s)+W_x\bigl((s_y,q_y)\bigr)=\wbd(q)+\PA(p,s)+F_x(q_y)-F_x(s_y).
    \]
    Since $\wbd(q)+F_x(q_y)$ does not depend on $s$, the point $s$ maximizes $\PA(p,s)-F_x(s_y)$ over the points $s\in Q_3(q)$ with $p_y\le s_y$. For this reason, for every point $p$, we store a \emph{row tree} whose keys are the ordinates of the points, and the value of the key $s_y$ is $\PA(p,s)-F_x(s_y)$ if the entry $\PA(p,s)$ has been computed. Then the maximum in Equation~\eqref{eq:ml-A-up} is an interval maximum query on the row tree of $p$ over the keys in $[p_y,q_y)$, and we obtain $\PA(p,q)$ by adding $\wbd(q)+F_x(q_y)$ to the result of this query.

    Analogously, for an entry $\PA(p,q)$ with $q\in Q_2(p)$, which is computed when $x=p_x$, we have $\PA(p,q)=\wbd(p)+\PA(r,q)+F_x(r_y)-F_x(p_y)$ for a point $r$ that attains the maximum in Equation~\eqref{eq:ml-A-low}, because the only point with ordinate $p_y$ is $p$, and $p_x=x$. Hence, for every point $q$, a \emph{column tree} stores at the key $r_y$ the value $\PA(r,q)+F_x(r_y)$, and the maximum in Equation~\eqref{eq:ml-A-low} is an interval maximum query on the column tree of $q$ over the keys in $(p_y,q_y]$.

    The stored values depend on $x$. When the sweep line reaches a point $t$, the value $F_x(y)$ decreases by $\win(t)$ for every $y>t_y$, and it does not change for $y\le t_y$. Hence we add $\win(t)$ to the values of all keys greater than $t_y$ in every row tree, and $-\win(t)$ in every column tree. When the sweep line reaches a point $u$, we first make these additions for $t=u$, then we compute the entries $\PA(p,q)$ with $\max\{p_x,q_x\}=u_x$ by interval maximum queries, and finally we insert them into their row and column trees.

    The other terms are evaluated with the analogous similar transformations, in the order given in Subsection~\ref{subsec:mlrch-sweep}. For the second term of Equation~\eqref{eq:ml-B}, the column tree of $q$ stores at the key $r_y$ the value $\PB(r,q)+F_x(\min\{r_y,q_y\})$; after the interval maximum query over the keys greater than $p_y$, we subtract $F_x(\min\{p_y,q_y\})$ and add $\wbd(p)$. For the third terms in the row of $p$ of table~$\PB$ or~$\PC$, a horizontal line with ordinate $y$ sweeps downwards, and a temporary tree stores at the key $s_x$ the value $\PB(p,s)-W_{s_x}([\max\{p_y,y\},s_y))$, or the same value with $\PC(p,s)$; at $y=q_y$ we query the keys smaller than $q_x$. For the second term of Equation~\eqref{eq:ml-C}, a horizontal line with ordinate $y$ sweeps upwards, and the column tree of $q$ stores at the key $r_x$ the value $\PC(r,q)-W_{r_x}((r_y,y])$; at $y=p_y$ we query the keys smaller than $p_x$. When a sweep line reaches a point $t$, the stored values change by $\pm\win(t)$ on a prefix or on a suffix of the keys, so each tree needs one addition. At each position of a sweep line, we first make these additions, then the interval maximum queries, and finally the insertions.
    
    There are $O(n)$ row and column trees and $O(n)$ temporary trees, each with $O(n)$ keys. Each entry requires a constant number of interval maximum queries and insertions, and each point causes at most one addition in each tree. Hence the algorithm performs $O(n^2)$ operations, each in $O(\log n)$ time, and it uses $O(n^2)$ space.

\bibliographystyle{elsarticle-num}
\bibliography{refs_f} 

@article{Agarwal2017,
  author  = {Agarwal, P. K. and Har-Peled, S. and Suri, S. and Y{\i}ld{\i}z, H. and Zhang, W.},
  title   = {Convex Hulls under Uncertainty},
  journal = {Algorithmica},
  volume  = {79},
  number  = {2},
  pages   = {340--367},
  year    = {2017},
  doi     = {10.1007/s00453-016-0195-y}
}

@article{Agrawal2020,
  author  = {Agrawal, A. and Li, Y. and Xue, J. and Janardan, R.},
  title   = {The Most-Likely Skyline Problem for Stochastic Points},
  journal = {Computational Geometry},
  volume  = {88},
  pages   = {101609},
  year    = {2020},
  doi     = {10.1016/j.comgeo.2020.101609}
}

@article{Beume2009,
  author  = {Beume, N. and Fonseca, C. M. and L{\'o}pez-Ib{\'a}{\~n}ez, M. and Paquete, L. and Vahrenhold, J.},
  title   = {On the complexity of computing the hypervolume indicator},
  journal = {IEEE Transactions on Evolutionary Computation},
  volume  = {13},
  number  = {5},
  pages   = {1075--1082},
  year    = {2009},
  doi     = {10.1109/TEVC.2009.2015575}
}

@article{Caraballo2021,
  author  = {Caraballo, L. E. and P{\'e}rez-Lantero, P. and Seara, C. and Ventura, I.},
  title   = {Maximum Box Problem on Stochastic Points},
  journal = {Algorithmica},
  volume  = {83},
  number  = {12},
  pages   = {3741--3765},
  year    = {2021},
  doi     = {10.1007/s00453-021-00882-z}
}

@inproceedings{Chan2013,
  author    = {Chan, T. M.},
  title     = {Klee's measure problem made easy},
  booktitle = {Proceedings of the 54th Annual IEEE Symposium on Foundations of Computer Science (FOCS 2013)},
  pages     = {410--419},
  year      = {2013},
  doi       = {10.1109/FOCS.2013.51}
}

@book{Fink2004RestrictedOrientation,
  author    = {Fink, E. and Wood, D.},
  title     = {Restricted-Orientation Convexity},
  series    = {Monographs in Theoretical Computer Science. An EATCS Series},
  publisher = {Springer},
  year      = {2004},
  isbn      = {978-3-642-62323-3},
  doi       = {10.1007/978-3-642-18849-7}
}

@article{Gonzalez2021,
  author  = {Gonz{\'a}lez-Aguilar, H. and Orden, D. and P{\'e}rez-Lantero, P. and Rappaport, D. and Seara, C. and Tejel, J. and Urrutia, J.},
  title   = {Maximum Rectilinear Convex Subsets},
  journal = {SIAM Journal on Computing},
  volume  = {50},
  number  = {1},
  pages   = {145--170},
  year    = {2021},
  doi     = {10.1137/19M1303010}
}

@misc{HarPeled2011,
  author = {Har-Peled, S.},
  title  = {On the expected complexity of random convex hulls},
  note   = {arXiv:1111.5340},
  year   = {2011}
}

@article{LiEtAl2015,
  author  = {Li, C. and Fan, C. and Luo, J. and Zhong, F. and Zhu, B.},
  title   = {Expected Computations on Color Spanning Sets},
  journal = {Journal of Combinatorial Optimization},
  volume  = {29},
  number  = {3},
  pages   = {589--604},
  year    = {2015},
  doi     = {10.1007/s10878-014-9764-7}
}

@article{Ottmann1984,
  author  = {Ottmann, T. and Soisalon-Soininen, E. and Wood, D.},
  title   = {On the Definition and Computation of Rectilinear Convex Hulls},
  journal = {Information Sciences},
  volume  = {33},
  number  = {3},
  pages   = {157--171},
  year    = {1984},
  doi     = {10.1016/0020-0255(84)90025-2}
}

@article{PerezLantero2016,
  author  = {P{\'e}rez-Lantero, P.},
  title   = {Area and Perimeter of the Convex Hull of Stochastic Points},
  journal = {The Computer Journal},
  volume  = {59},
  number  = {8},
  pages   = {1144--1154},
  year    = {2016},
  doi     = {10.1093/comjnl/bxv124}
}

@article{PerezLantero2024,
  author  = {P{\'e}rez-Lantero, P. and Seara, C. and Urrutia, J.},
  title   = {Rectilinear Convex Hull of Points in {3D} and Applications},
  journal = {Journal of Global Optimization},
  volume  = {90},
  number  = {2},
  pages   = {551--571},
  year    = {2024},
  doi     = {10.1007/s10898-024-01402-3}
}

@book{PreparataShamos1985,
  author    = {Preparata, F. P. and Shamos, M. I.},
  title     = {Computational Geometry: An Introduction},
  publisher = {Springer-Verlag},
  address   = {New York},
  year      = {1985},
  doi       = {10.1007/978-1-4612-1098-6}
}

@article{Rawlins1991,
  author  = {Rawlins, G. J. E. and Wood, D.},
  title   = {Restricted-Oriented Convex Sets},
  journal = {Information Sciences},
  volume  = {54},
  number  = {3},
  pages   = {263--281},
  year    = {1991},
  doi     = {10.1016/0020-0255(91)90054-X}
}

@inproceedings{Suri2013,
  author    = {Suri, S. and Verbeek, K. and Y{\i}ld{\i}z, H.},
  title     = {On the Most Likely Convex Hull of Uncertain Points},
  booktitle = {Algorithms -- ESA 2013},
  series    = {Lecture Notes in Computer Science},
  volume    = {8125},
  pages     = {791--802},
  publisher = {Springer},
  year      = {2013},
  doi       = {10.1007/978-3-642-40450-4_67}
}

@article{Xue2019,
  author  = {Xue, J. and Li, Y. and Janardan, R.},
  title   = {On the Expected Diameter, Width, and Complexity of a Stochastic Convex Hull},
  journal = {Computational Geometry},
  volume  = {82},
  pages   = {16--31},
  year    = {2019},
  doi     = {10.1016/j.comgeo.2019.04.002}
}

@inproceedings{Yildiz2011,
  author    = {Y{\i}ld{\i}z, H. and Foschini, L. and Hershberger, J. and Suri, S.},
  title     = {The union of probabilistic boxes: maintaining the volume},
  booktitle = {Algorithms -- ESA 2011},
  series    = {Lecture Notes in Computer Science},
  volume    = {6942},
  publisher = {Springer},
  pages     = {591--602},
  year      = {2011},
  doi       = {10.1007/978-3-642-23719-5_50}
}

@book{ORourke1998,
  author    = {O'Rourke, J.},
  title     = {Computational Geometry in {C}},
  edition   = {Second},
  publisher = {Cambridge University Press},
  address   = {Cambridge},
  year      = {1998}
}

@article{Chvatal1980,
  author  = {Chv{\'a}tal, V. and Klincsek, G.},
  title   = {Finding largest convex subsets},
  journal = {Congressus Numerantium},
  volume  = {29},
  pages   = {453--460},
  year    = {1980}
}

@inproceedings{Avis1985,
  author    = {Avis, D. and Rappaport, D.},
  title     = {Computing the largest empty convex subset of a set of points},
  booktitle = {Proceedings of the 1st Annual Symposium on Computational Geometry},
  publisher = {ACM},
  address   = {New York},
  pages     = {161--167},
  year      = {1985}
}

@article{BautistaSantiago2011,
  author  = {Bautista-Santiago, C. and D{\'\i}az-B{\'a}{\~n}ez, J. M. and Lara, D. and P{\'e}rez-Lantero, P. and Urrutia, J. and Ventura, I.},
  title   = {Computing optimal islands},
  journal = {Operations Research Letters},
  volume  = {39},
  number  = {4},
  pages   = {246--251},
  year    = {2011}
}
 
\end{document}